\documentclass[prx,aps,nofootinbib,amssymb,twocolumn,superscriptaddress,10pt]{revtex4-2}
\usepackage[utf8]{inputenc}

\usepackage{lipsum}

\usepackage{graphicx}

\usepackage{tikz}
\usetikzlibrary{arrows.meta}

\usepackage{standalone}

\usepackage[dvipsnames]{xcolor} 

\usepackage[normalem]{ulem}

\usepackage[colorlinks=true, linkcolor=blue, citecolor=blue, urlcolor=blue]{hyperref}

\usepackage{amsmath, amssymb, amsfonts}

\usepackage{bm}

\usepackage{dsfont}

\usepackage[version=4]{mhchem}

\renewcommand{\dag}{\dagger}
\usepackage{braket}

\newcommand{\lang}{\langle}
\newcommand{\rang}{\rangle}
\newcommand{\hArr}{\Leftrightarrow}

\newcommand{\uarr}{\uparrow}
\newcommand{\darr}{\downarrow}

\newcommand{\kk}{\mathbf k}
\newcommand{\pp}{\mathbf p}
\newcommand{\qq}{\mathbf q}
\newcommand{\RR}{\mathbf R}
\newcommand{\rr}{\mathbf r}

\newcommand{\QQ}{\mathbf Q}

\newcommand{\kktext}[1]{${\mathbf k\text{#1}}$}

\newcommand{\secref}[1]{Sec.~\ref{#1}}
\newcommand{\figref}[1]{Fig.~\ref{#1}}

\newcommand{\equref}[1]{Eq.~(\ref{#1})}
\newcommand{\appref}[1]{Appendix~\ref{#1}}

\newcommand{\params}[1]{\textit{#1}}

\begin{document}

\title{Superconductivity and antiferromagnetism in Hubbard clusters with a twist: \\ Results from the momentum-mixing Hatsugai--Kohmoto Model}

\author{Guilherme Botelho}
%\email{g.botelho@mail.utoronto.ca}

\affiliation{Department of Physics, University of Toronto, 60 St. George Street, Toronto, ON, M5S 1A7 Canada}

\author{Valentin Cr\'epel}
\affiliation{Department of Physics, University of Toronto, 60 St. George Street, Toronto, ON, M5S 1A7 Canada}

\date{\today}

\begin{abstract}
We investigate the phase diagram of the momentum-mixing Hatsugai--Kohmoto (MMHK) model with an additional pairing term. The MMHK model mixing $n$ momenta is unitarily equivalent to a collection of $n$-site Hubbard clusters with twisted boundary conditions, with each twist promoted to a conserved quantum number. 
For $n = 1$, it reduces to the original HK model, an exactly solvable Mott insulator in which pairing can be treated analytically. 
We show that momentum mixing ($n > 1$) reintroduces short-range correlations, bringing this solvable model close to the phenomenology of the Hubbard model in the manner of a cluster approximation.
To this end, we introduce a self-consistent exact diagonalization algorithm that treats the kinetic and interaction terms exactly and the pairing at the mean-field level, at finite temperature. 
On a square lattice with nearest-neighbor hopping $t$ and repulsive interaction $U$, we find that a $2\times 2$ cluster already yields a divergent antiferromagnetic spin susceptibility at half filling, and suppresses $s$-wave pairing while leaving $d$-wave superconductivity robust for intermediate-to-large $U$.
At $U/t = 4$, its phase diagram with $d$-wave pairing exhibits a superconducting dome next to an antiferromagnetically correlated Mott insulator, reminiscent of the cuprates.
\end{abstract}

\maketitle

%%%%%%%%%%%%%%%%%%%%%%%%%%%%%%%%%%%%%%%%%%%%%%%%%%%%%%%%%%%%%%%%%%%%%%%%%%%%%%%
\section{Introduction}
\label{sec:intro}

Interacting quantum many-body problems can be solved exactly only on small systems, since their Hilbert space grows exponentially with the number of sites. However, in condensed matter physics, we are often interested in problems with correlations extending over only a few lattice sites. It is then natural to divide the full lattice into clusters, each larger than the correlation length, and to treat the correlations within each cluster exactly.

Concretely, when a lattice of ${N = N_c n}$ sites is partitioned into $N_c$ clusters of $n$ sites, centered at the positions $\RR_i$ of a superlattice, any Hamiltonian can be written as
\begin{align}
H = \sum_i H_{\mathrm{cl}}(i) + \sum_{i\neq j} H_{\mathrm{coupling}}(i,j),
\label{eq:cluster-split}
\end{align}
with $H_{\mathrm{cl}}(i)$ the Hamiltonian of the isolated cluster $i$, and $H_{\mathrm{coupling}}(i,j)$ collecting all terms connecting clusters $i$ and $j$. This decomposition is the basis of cluster perturbation theory~\cite{senechalSpectralWeightHubbard2000}, the dynamical cluster approximation~\cite{hettlerDynamicalClusterApproximation2000}, cellular dynamical mean-field theory~\cite{kotliarCellularDynamicalMean2001} and density-matrix embedding theory~\cite{kniziaDensityMatrixEmbedding2012}, all of which solve the cluster exactly and its coupling to the rest of the lattice approximately~\cite{maierQuantumClusterTheories2005}. In these methods, the cluster size is both the control parameter and the bottleneck: the solution becomes that of the original problem as $n \to N$, but the calculation is only tractable for small clusters. These methods capture the physics of the full lattice whenever the relevant correlations fit within a single cluster and the approximate treatment of the inter-cluster coupling does not destroy them.

The Hubbard model~\cite{hubbardElectronCorrelationsNarrow1963} is naturally suited to this decomposition, with $H_{\mathrm{cl}}(i)$ collecting the intra-cluster hopping and on-site repulsion, and $H_{\mathrm{coupling}}(i,j)$ describing hopping between neighboring clusters. The latter is block diagonal in the momentum $\kk$ conjugate to cluster position, while the on-site repulsion is local in real space and couples all cluster momenta. No single-particle basis diagonalizes both terms, and one of them has to be approximated.

One route is to stay in the real-space cluster basis and replace the coupling by a bath, which is the starting point of embedding methods; these recover the lattice physics once the cluster is large enough. In two dimensions, this program has led to many insights over decades of analytical and numerical work, but certain questions, in particular the existence and origin of superconductivity in the ground state, remain unsettled~\cite{leeDopingMottInsulator2006, arovasHubbardModel2022, xuCoexistenceSuperconductivityPartially2024, rothSuperconductivityTwodimensionalHubbard2025}.

Here we follow a different route. Rather than approximating the inter-cluster hopping, we replace the Hubbard repulsion with an infinite-range center-of-mass conserving interaction, following recent developments around the Hatsugai--Kohmoto (HK) model~\cite{hatsugaiExactlySolvableModel1992, phillipsExactTheorySuperconductivity2020, maiTwistingHubbardModel2026, maiGreenfunctionZerosEncode2026, zhouTrackingUnconventionalSuperconductivity2026, hahnMultibandSuperconductivityExactly2026, desortManybodyBerryCurvatures2026}. In momentum space, this interaction is an on-site repulsion within the $n$-site cluster, reproducing the Hubbard model as $n \to N$. The cluster momentum becomes a good quantum number, and each interacting $\kk$ sector can be solved exactly, bypassing the need for a bath, at the cost of coupling arbitrarily distant clusters in real space. This is the momentum-mixing HK (MMHK) model~\cite{maiTwistingHubbardModel2026},
\begingroup
\everydisplay\expandafter{\the\everydisplay\advance\displaywidth 1em\relax}
\begin{align}
H^{(n)} &= {\sum_\kk}' H_\kk^{(n)},
\label{eq:mmhk}
\\
H_\kk^{(n)}  &= \sum_{\alpha\beta\sigma} t^{\alpha\beta}(\kk)\, c^\dag_{\kk\alpha\sigma}c_{\kk\beta\sigma} + U\sum_\alpha \hat n_{\kk\alpha\uarr}\hat n_{\kk\alpha\darr} -\mu \hat N_\kk,
\label{eq:twisted-cluster}
\end{align}
\endgroup
where $\alpha=1,\ldots,n$ labels the sites within a cluster, $c_{\kk\alpha\sigma}$ annihilates an electron with cluster momentum $\kk$ and spin $\sigma$ on site $\alpha$, $\hat n_{\kk\alpha\sigma} = c^\dag_{\kk\alpha\sigma}c_{\kk\alpha\sigma}$ are the number operators, $\mu$ is the chemical potential, $\hat N_\kk = \sum_{\alpha \sigma} \hat n_{\kk\alpha\sigma}$ is the electron number operator in sector $\kk$, $U \ge 0$ is the repulsive interaction strength, and the primed sum indicates that $\kk$ runs through the reduced Brillouin zone (rBZ) of the superlattice. Finally, $t^{\alpha\beta}(\kk)$ is the hopping matrix of the $n$-site cluster, in which hopping across a bond $\rr$ acquires the phase $e^{i\kk\cdot\rr}$~\cite{maiTwistingHubbardModel2026}. The different values of $\kk$ thus label decoupled copies of the same finite cluster, which only share a common chemical potential $\mu$: the total number of electrons is $N_e = \lang \hat N\rang$, with $\hat N = \sum_\kk' \hat N_\kk$, and its distribution among the sectors is decided by the energetics of the whole lattice.

At this point, we note that $H_\kk^{(n)}$ is unitarily equivalent to a Hubbard model on an $n$-site cluster with the appropriate twisted boundary condition~\cite{baiProofThatMomentum2025, manning-coeDecomposingMomentumScales2026}. In the grand canonical ensemble, the sum over momenta is then analogous to averaging over uniformly spaced twist angles~\cite{grosBoundaryConditionIntegration1992, grosControlFinitesizeCorrections1996, linTwistaveragedBoundaryConditions2001, manning-coeDecomposingMomentumScales2026}. Therefore, sampling more \kktext{-points} refines the momentum resolution without enlarging the interacting Hilbert space: the cost of solving the model is set by the cluster size $n$ rather than by the number of sites in the full lattice, and the momentum sectors can be solved independently and in parallel. The advantage of MMHK over the twist-averaging framework is the interpretation of each twist as a physical momentum of a real-space model. In the MMHK model, the interaction explicitly couples the set of \kktext{-points} separated by certain vectors, which we call the ``mixing momenta''~\cite{manning-coeDecomposingMomentumScales2026}, and allows for more general couplings, including coupling distinct momentum sectors via a Bardeen–Cooper–Schrieffer (BCS) pairing term. In the twist-averaging framework, where the interaction remains that of the original Hubbard model, this would amount to mixing clusters with different boundary conditions, \textit{i.e.} gauge-inequivalent systems, which is hardly justifiable.

Several results show that this model exhibits nontrivial correlated physics even for small cluster sizes. At one end of the family, the original HK system $H^{(1)}$ features a Mott insulator at half filling as soon as $U$ exceeds the bandwidth~\cite{hatsugaiExactlySolvableModel1992, heinrichFermionCondensationGeneralized2026a}. It is minimal in a formal sense as well: a Fermi liquid possesses an emergent $\mathbb Z_2$ symmetry at its Fermi surface, the particle-hole transformation of one spin species, ${c_{\kk\uarr} \to c^\dag_{\kk\uarr}}$ with ${c_{\kk\darr} \to c_{\kk\darr}}$~\cite{andersonSymmetriesFermionFluids2001}; the HK interaction is the simplest one that breaks it~\cite{huangDiscreteSymmetryBreaking2022}, and the resulting infrared behavior is stable against local perturbations~\cite{zhaoProofStableFixed2023a}. 
$H^{(1)}$ also offers a setting in which superconductivity near a Mott insulator can be studied directly: upon adding a BCS pairing term, the doped HK Mott insulator develops a superconducting instability, with the resulting exactly solvable HK superconductor outside of the conventional BCS framework~\cite{phillipsExactTheorySuperconductivity2020, zhaoThermodynamicsExactlySolvable2022}. Since the MMHK interaction is diagonal in $\kk$ for all $n$, the HK fixed point is shared by the whole family, and $n$ controls the short-range correlations on top of it, with $H^{(n)}$ capturing qualitatively different physics already for small $n$. In one dimension, 10-site clusters already accurately capture spin-charge separation \cite{ibrahimSpinchargeSeparation1d2026}, while in two dimensions, mixing momenta separated by $(\pi,\pi)$ enhances antiferromagnetic correlations in the Mott phase, with double occupancies and spectral properties approaching those of the Hubbard model~\cite{maiTwistingHubbardModel2026}.

% The original HK model and its orbital extension also provide a valuable setting to study topology~\cite{desortQuantizedNonquantizedHall2025}, altermagnetism~\cite{rickeltHatsugaiKohmotolikeModelsAltermagnets2026}, and multiband superconductivity~\cite{hahnMultibandSuperconductivityExactly2026} in a system with strong interactions. 

This raises a natural question: what becomes of the exactly solvable superconducting state of the single-site model once the cluster is enlarged and short-range correlations set in? Since the attraction is supplied by hand, the question is not whether pairing arises, but which channels the growing short-range correlations tolerate. We address it by adding a BCS pairing term to $H^{(n)}$ and treating this term alone at the mean-field level; the kinetic energy and the MMHK interaction are treated exactly.

Our contribution is twofold. First, we introduce a self-consistent exact diagonalization (SCED) algorithm, allowing for finite-temperature calculations on the MMHK model with pairing. Then, we use this solver to explore the physics of that system on the square lattice, a setting of special importance for cuprate physics~\cite{andersonResonatingValenceBond1987, qinHubbardModelComputational2022}.
Our numerical architecture is built on the factorization of \equref{eq:mmhk}, allowing for $\kk$-resolved exact diagonalization in which each momenta is diagonalized independently, using its particle-number, spin, and lattice symmetries, and in parallel. Pairing breaks the separate conservation of $N_\kk$ and $N_{-\kk}$ but couples only these two sectors, so that the problem remains block diagonal in momentum pairs. We iteratively diagonalize the $\pm\kk$ blocks, update the order parameter through its gap equation, and compare the free energies of the converged solutions, a last step required to ensure the global minimum of the free energy was found~\cite{zhaoThermodynamicsExactlySolvable2022}. A complete implementation of the self-consistent exact diagonalization (SCED) solver for the MMHK model with an added pairing term is publicly available~\cite{baos_mmhk_sc_diag}.

We show that several hallmarks of the Hubbard model are already recovered within MMHK for clusters as small as $n = 4$. 
For the MMHK model on a square lattice, we observe that the ferromagnetic (FM) and antiferromagnetic (AFM) spin susceptibilities are strongly dependent on the cluster size. In the Mott phase of the original HK model ($n = 1$), the FM susceptibility diverges as $T \to 0$, while the AFM susceptibility remains finite, with the opposite happening for a 4-site cluster. By adding a pairing term, we observe that, at zero temperature, the single-site limit is weakly superconducting at intermediate-to-strong repulsion $U/t \gtrsim 4$, while larger clusters have stronger pairing in this regime, especially in the $d$-wave channel. At finite temperature and ${U/t = 4}$, we show that local correlations greatly suppress $s$-wave pairing, favoring $d$-wave superconductivity. Finally, we show that the phase diagram of $H^{(4)}$, with $U/t = 4$ and an external $d$-wave pairing term, places a superconducting dome next to a Mott insulator with antiferromagnetic correlations, highly reminiscent of the phenomenology of cuprate superconductors~\cite{husseyPhenomenologyNormalState2008}.

The remainder of the paper is organized as follows. \secref{sec:model} introduces the cluster basis, the pairing term, and the symmetries used by the solver. \secref{sec:methods} describes the SCED algorithm for arbitrary lattice and cluster geometry. \secref{sec:results} presents the results for a square lattice, and \secref{sec:conclusion} concludes.

\section{Model}
\label{sec:model}
In this work, we probe how the superconducting state and magnetic properties of the original HK model~\cite{phillipsExactTheorySuperconductivity2020} evolve as short-range Hubbard correlations are reintroduced via momentum mixing~\cite{maiTwistingHubbardModel2026}. To that end, we add a pairing term $H_p$, of the usual BCS form, to the MMHK model:
\begin{align}
H_{\text{SC}}^{(n)} = H^{(n)} + H_p, \qquad H_p = -\frac{g}{N}\hat \Delta^\dag \hat \Delta,
\end{align}
where $g$ is the strength of the attractive interaction, ${\hat \Delta^\dag = {\sum_\kk}V_{\kk}c_{\kk \uarr}^\dag c_{-\kk \darr}^\dag}$ is the pairing amplitude operator, written as a sum over the first Brillouin zone (FBZ), and the form factor $V_\kk$ sets the pairing symmetry~\cite{bruusManyBodyQuantum2004}. We will primarily consider $s$-wave ($V_\kk = 1$) and $d_{x^2 - y^2}$-wave (${V_\kk = \cos k_x - \cos k_y}$), on the square lattice, throughout this work. This is dubbed the MMHK+SC model.

This Hamiltonian describes superconductivity in a doped Mott insulator with on-site repulsion within each cluster and, via a mean-field decoupling of $H_p$, is solvable at finite $T$ for small $n$, allowing us to precisely answer questions about superconductivity in a Hubbard-like setting.
In the remainder of this section, we introduce momentum mixing, outline our mean-field decoupling, and examine the symmetries of the system.

\subsection{Momentum mixing}
\label{subsec:mm}
Momentum mixing consists of enlarging the unit cell of a Bravais lattice to an $n$-site cluster, and making the interaction local in the reduced Brillouin zone (rBZ) of the clustered lattice. We describe this as primarily a geometric process and introduce the associated change of basis for fermionic operators, following Ref.~\cite{maiTwistingHubbardModel2026}.

Consider a lattice $\Lambda_0$. Grouping $n$ sites to form a supercell defines a new lattice, denoted $\Lambda_c$. Their reciprocal lattices are $\Lambda_0^*$ and $\Lambda_c^*$, and their respective FBZs are denoted by $\text{FBZ}_0$ and rBZ. The rBZ is $n$ times smaller than the $\text{FBZ}_0$, and the $n$ vectors of the new reciprocal lattice that lie in the $\text{FBZ}_0$ are termed the mixing momenta $\mathbf Q = \Lambda_c^* \cap \text{FBZ}_0$, because local interactions in the rBZ mix states whose momenta differ by a vector $\qq \in \QQ$ in the $\text{FBZ}_0$. Three sets of momenta thus appear, and we distinguish their sums by primes: $\sum_\kk$ runs over $\text{FBZ}_0$, $\sum_\kk'$ over the rBZ, and $\sum_\kk''$ over $\QQ$. The tiling of $\text{FBZ}_0$ by rBZ then reads $\sum_\kk f(\kk) = \sum'_{\mathbf p} \sum''_\qq f(\mathbf p + \qq)$ for any function $f$.
The corresponding change of basis for the fermionic operators is given by:
\begin{align}
c_{\kk \sigma} &= \frac1{\sqrt n}\sum_\alpha   c_{\kk \alpha \sigma} &\text{(clustering)},
\label{eq:cluster}
\\[0.2cm]
c_{\kk \alpha \sigma} &= \frac1{\sqrt n}{\sum_{\qq}}'' e^{i\qq \cdot \rr_\alpha} c_{\kk + \qq \sigma}  &\text{(unclustering)},
\label{eq:uncluster}
\end{align}
where $\alpha \in \{1, \dots, n\}$ is the orbital index, and $\rr_\alpha$ is the position of orbital $\alpha$ within the supercell.

The MMHK model in \equref{eq:mmhk} is built by applying \equref{eq:cluster} to the usual hopping term, and then adding a ${\kk\text{-local}}$ interaction in the clustered basis. Applying the unclustering operation shows that momenta in the $\text{FBZ}_0$ differing by a vector $\qq \in \QQ$ now couple~\cite{maiTwistingHubbardModel2026}:
\begin{align}
U{\sum_{\kk\alpha}}' \hat n_{\kk\alpha\uarr}\hat n_{\kk\alpha\darr} =  \frac{U}{n}{\sum_{\kk}}{\sum_{\pp, \qq}}''
c_{\kk \uparrow}^\dagger c_{\kk - \qq \uparrow}
c_{\kk + \pp \downarrow}^\dagger c_{\kk + \pp + \qq\downarrow}. \hspace{-0.5em}
\end{align}
This is the physical insight MMHK provides about the twist averaging process: it is equivalent to coupling only certain momenta in the $\text{FBZ}_0$ while keeping the different $\kk \in$ rBZ decoupled. A similar calculation shows that the pairing operator in the clustered basis is also a sum of local-in-$\kk$ terms (see \appref{app:bcs}):
\begin{align}
\hat \Delta ^\dag &= \frac1n{\sum_\kk}'{\sum_\qq}''V_{\kk + \qq} \sum_{\alpha \beta} e^{i\qq \cdot (\rr_\alpha - \rr_\beta)}  c_{\kk \alpha \uarr}^\dag c_{-\kk \beta \darr}^\dag.
\label{eq:delta-cluster}
\end{align}

\subsection{Mean-Field decoupling}
\label{subsec:mf}
The kinetic and interaction terms are studied exactly, while pairing is treated within mean-field~\cite{bruusManyBodyQuantum2004}:
\begin{align}
\hat \Delta^\dag \hat \Delta \approx \hat \Delta^\dag \lang \hat \Delta \rang + \lang \hat \Delta^\dag \rang \hat \Delta - \lang \hat \Delta^\dag \rang \lang \hat \Delta \rang,
\end{align}
which results in the Hamiltonian
\begin{align}
H_\text{MF}^{(n)} &= H^{(n)} - (\Delta \cdot \hat \Delta^\dag + \text{h.c.})  + \frac{N|\Delta|^2}{g},
\label{eq:ham-full}
\end{align}
where $\Delta$ is the superconducting pairing amplitude, which for real $V_\kk$ can be chosen as real, and corresponds to the order parameter of the mean-field transition, obtained via the self-consistent equation:
\begin{align}
\Delta &= \frac{g}{N}\lang \hat \Delta \rang.
\label{eq:delta-sc}
\end{align}

This construction has the advantage of coupling only the $\pm \kk$ subspaces, allowing us to write the mean-field MMHK+SC model as a sum of terms which act on independent sectors, similarly to the MMHK model:
\begin{align}
H_\text{MF}^{(n)} &= {\sum_{\kk \ge 0}}' H_{\kk(\text{MF})}^{(n)}   + \frac{N|\Delta|^2}{g},
\label{eq:ham-mf-n}
\\[0.2cm]
H_{\kk(\text{MF})}^{(n)} & = H_\kk^{(n)} - (\Delta \cdot \hat \Delta_\kk^\dag + \text{h.c.}) + (\kk \to -\kk),
\label{eq:ham-k}
\end{align}
where the sum is over half the rBZ, and $\hat \Delta_\kk^\dag$ is the portion of $\hat \Delta^\dag$ which acts on $\pm\kk$:
\begin{align}
\hat \Delta^\dag_\kk &= \frac1n{\sum_\qq}''V_{\kk + \qq} \sum_{\alpha \beta} e^{i\qq \cdot (\rr_\alpha - \rr_\beta)}  c_{\kk \alpha \uarr}^\dag c_{-\kk \beta \darr}^\dag.
\end{align}

The Hamiltonian in \equref{eq:ham-mf-n} can be solved via SCED by iteratively diagonalizing it with a fixed $\Delta$ and enforcing the self-consistency condition in \equref{eq:delta-sc} until the order parameter converges, as described further in \secref{sec:methods}.

\subsection{Symmetries}
\label{subsec:sym}
We now use symmetries to lower the exact diagonalization cost of \equref{eq:ham-k}. This Hamiltonian involves $4n$ single-particle states: two coupled momenta and two possible spins for each of the $n$ available orbitals. Hence its many-body Hilbert space has dimension $2^{4n}$, factorizing to two independent spaces of dimension $2^{2n}$ when $g = 0$. Using spin and momentum conservation, this large Hamiltonian is block-diagonalized, and then equivalent \kktext{-points} are identified via crystalline symmetries. 

The first symmetry is conservation of spin along $z$:
\begin{align}
[H_{\kk(\text{MF})}^{(n)}, S^z_{\kk}] = 0,
\end{align}
where $S^z_{\kk}$ is the total spin operator, given by:
\begin{equation}
S^z_{\kk} = \frac12\sum_\alpha \begin{cases}
(\hat n_{\kk \alpha \uarr} - \hat n_{\kk \alpha \darr}) &\text{if } g = 0
\\[0.2cm]
(\hat n_{\kk \alpha \uarr} - \hat n_{\kk \alpha \darr}) + (\hat n_{-\kk \alpha \uarr} - \hat n_{-\kk \alpha \darr}) &\text{if } g \ne 0
\end{cases}.
\end{equation}
This is highly unusual, as a general interaction conserves only the total spin, not its momentum-resolved counterpart. Here this property follows from the decoupling of the different $\kk$ modes in our model.

We also have conservation of momentum
\begin{align}
[H_{\kk(\text{MF})}^{(n)}, P_{\kk}] = 0,
\end{align}
where $P_{\kk}$ is the momentum operator at each sector
\begin{align}
P_{\kk} &= \sum_{\alpha\sigma}\begin{cases}
\hat n_{\kk \alpha \sigma} &\text{if } g = 0
\\[0.2cm]
\hat n_{\kk \alpha \sigma} - \hat n_{-\kk \alpha \sigma} &\text{if } g \ne 0
\end{cases},
\end{align}
which for $g = 0$ is equal to the number operator at $\kk$, and this commutator then expresses particle conservation in each $\kk$ sector. As an example, for $n = 4$ and $g > 0$ the Hilbert space has dimension $2^{4 \times 4} = 65536$, while the largest subspace has only $4900$ states.

Rotation and inversion symmetries present in the underlying lattice are preserved by the BCS interaction up to a gauge transformation, and can also be leveraged to reduce the number of distinct \kktext{-points} we have to solve, assuming the chosen cluster geometry also preserves those symmetries. This leads to a smaller set of inequivalent \kktext{-points}, from which observables are computed by weighting local results.

\section{Numerical methods}
\label{sec:methods}
Here we describe our implementation of SCED, namely \kktext{-point} generation for the clustered lattice, and how we enforce self-consistency, in order to solve the mean-field MMHK+SC model in \equref{eq:ham-full}. This algorithm is the basis for a custom multithreaded solver written in Julia, which leverages the symmetries of the Hamiltonian described in \secref{subsec:sym} to reduce problem size and speed up calculations, and is publicly available~\cite{baos_mmhk_sc_diag}.

The user supplies the hoppings $t^{\alpha\beta}(\mathbf{k})$, the interaction strength $U$, the chemical potential $\mu$, the pairing strength $g$, the form factor $V_\mathbf k$, the temperature $T$, the dimensionality $d$, the linear system size $L$, the number of mixed momenta $n$, and the cluster geometry.

\begin{figure}[t]
  \centering
  \setlength{\abovecaptionskip}{-2pt}
  % This allows local definitions to also be exported
\begingroup

% Colors for the Figure
\definecolor{latcol}{HTML}{1800AD}   % lattice sites (unchanged)
\definecolor{arrcol}{HTML}{E8590C}   % kept for the (empty) lab style
\definecolor{colOne}{HTML}{E8590C}   % n = 1  : orange
\definecolor{colTwo}{HTML}{2B8A3E}   % n = 2  : green
\definecolor{colFour}{HTML}{D6336C}  % n = 4  : magenta

% General settings
\tikzset{
  site/.style    = {fill=latcol, draw=none},
  gridline/.style= {gray!30, line width=0.4pt},
  % colour is now supplied per use, e.g. \draw[cell, draw=colOne, fill=colOne]
  cell/.style    = {line width=1.4pt, fill opacity=0.2},
  % colour is now supplied per use, e.g. \draw[lvec, colOne]
  lvec/.style    = {line width=1.3pt, -{Stealth[length=2.2mm,width=1.6mm]}},
  lab/.style     = {arrcol, font=\large},
  % panel letter label (top-left corner of each panel)
  panel/.style   = {anchor=north west, font=\large\bfseries, inner sep=0pt},
  % small n-label sitting just outside the top-left corner of a cell
  nlab/.style    = {font=\scriptsize, anchor=south east, inner sep=0.5pt}
}

% Lattice grid and points
\def\clattice{%
  \foreach \i in {1,...,4}{
    \draw[gridline] (\i,0.6) -- (\i,4.4);
    \draw[gridline] (0.6,\i) -- (4.4,\i);
  }}
\def\csites{%
  \foreach \x in {1,...,4}
    \foreach \y in {1,...,4}
      \fill[site] (\x,\y) circle (0.09);}

% MAIN DIAGRAM
\resizebox{\linewidth}{!}{%
\begin{tikzpicture}

%% a) FBZs
\begin{scope}[xshift=0cm, yshift=4.6cm]
  \def\p{1.6}   % length corresponding to k = pi

  \begin{scope}[shift={(2.5,2.5)}]
    % Zones, drawn largest to smallest
    % n = 1 : square of side 2pi
    \draw[colOne, line width=1.4pt, fill=colOne, fill opacity=0.15]
      (-\p,-\p) rectangle (\p,\p);
    % n = 2 : diamond with vertices (+-pi,0), (0,+-pi)
    \draw[colTwo, line width=1.4pt, fill=colTwo, fill opacity=0.20]
      (0,\p) -- (\p,0) -- (0,-\p) -- (-\p,0) -- cycle;
    % n = 4 : square of side pi
    \draw[colFour, line width=1.4pt, fill=colFour, fill opacity=0.20]
      (-0.5*\p,-0.5*\p) rectangle (0.5*\p,0.5*\p);

    % Axes
    \draw[-{Stealth[length=2mm,width=1.5mm]}, gray!70!black, line width=0.8pt, opacity=1.0]
      (-1.25*\p,0) -- (1.25*\p,0) node[right, black] {$k_x$};
    \draw[-{Stealth[length=2mm,width=1.5mm]}, gray!70!black, line width=0.8pt, opacity=1.0]
      (0,-1.25*\p) -- (0,1.25*\p) node[above, black] {$k_y$};

    % Ticks and tick labels (pi/2 typeset as a fraction)
    \foreach \t/\lab in {0.5/{\frac{\pi}{2}}, 1/{\pi}} {
      \draw[gray!70!black] (\t*\p,-0.05) -- (\t*\p,0.05);
      \draw[gray!70!black] (-0.05,\t*\p) -- (0.05,\t*\p);

      % horizontal-axis labels: shifted to the right
      \node[below=0.5pt, xshift=4.5pt, font=\footnotesize] at (\t*\p,0) {$\lab$};

      % vertical-axis labels: shifted up
      \node[left=-1.0pt, yshift=5.5pt, font=\footnotesize] at (0,\t*\p) {$\lab$};
    }

    % Zone labels, colours matched to the zones
    \node[font=\small, text=colOne!85!black, anchor=north east, inner sep=2pt]
      at (-0.45*\p,-1.02*\p) {$n=1$};

    \node[font=\small, text=colTwo, anchor=south, rotate=-45, inner sep=1pt]
      at (-0.68*\p,-0.63*\p) {$n=2$};

    \node[font=\small, text=colFour, anchor=north, inner sep=1.5pt]
      at (0*\p,-0.5*\p) {$n=4$};
  \end{scope}

  \node[panel] at (-0.1,4.8) {a)};
\end{scope}

%% b) n = 1
\begin{scope}[xshift=5cm, yshift=4.6cm]
  \clattice
  \draw[cell, draw=colOne, fill=colOne] (1.5,1.5) rectangle (2.5,2.5);
  \csites
  \draw[lvec, colOne] (2,2) -- (3,2) node[lab, right=2pt] {};
  \draw[lvec, colOne] (2,2) -- (2,3) node[lab, above=2pt] {};
  \node[nlab, text=colOne!85!black] at (1.55,2.55) {$n=1$};
  \node[panel] at (-0.1,4.8) {b)};
\end{scope}

%% c) n = 2  (2x1 rectangle, lattice vectors (1,1) and (1,-1))
\begin{scope}[xshift=0cm]
  \clattice
  \draw[cell, draw=colTwo, fill=colTwo] (1.5,1.5) rectangle (3.5,2.5);
  \csites
  \draw[lvec, colTwo] (2,2) -- (3,3) node[lab, above right=0pt] {};
  \draw[lvec, colTwo] (2,2) -- (3,1) node[lab, below right=0pt] {};
  \node[nlab, text=colTwo] at (1.55,2.55) {$n=2$};
  \node[panel] at (-0.1,4.8) {c)};
\end{scope}

%% d) n = 4
\begin{scope}[xshift=5cm]
  \clattice
  \draw[cell, draw=colFour, fill=colFour] (1.5,1.5) rectangle (3.5,3.5);
  \csites
  \draw[lvec, colFour] (2,2) -- (4,2) node[lab, right=2pt] {};
  \draw[lvec, colFour] (2,2) -- (2,4) node[lab, above=2pt] {};
  \node[nlab, text=colFour] at (1.55,3.55) {$n=4$};
  \node[panel] at (-0.1,4.8) {d)};
\end{scope}

\end{tikzpicture}}
\endgroup
  \caption{Cluster geometries with ${n=1, 2, 4}$ sites on a 2D square lattice with lattice parameter $a = 1$. \textbf{a)} Reduced Brillouin zone (rBZ) for each of the three relevant cluster geometries. \textbf{b)} Single-site cluster, with mixing momenta ${\mathbf Q_1 = \{(0, 0)\}}$; the original HK model. \textbf{c)} Two-site cluster, with ${\mathbf Q_2 = \{(0, 0), (\pi, \pi)\}}$, where $(\pi, \pi)$ is the wavevector associated with antiferromagnetic (AFM) order. \textbf{d)} Four-site cluster, which has ${\mathbf Q_4 = \{(0, 0), (0, \pi), (\pi, 0), (\pi, \pi)\}}$.}
  \label{fig:clusters}
\end{figure}
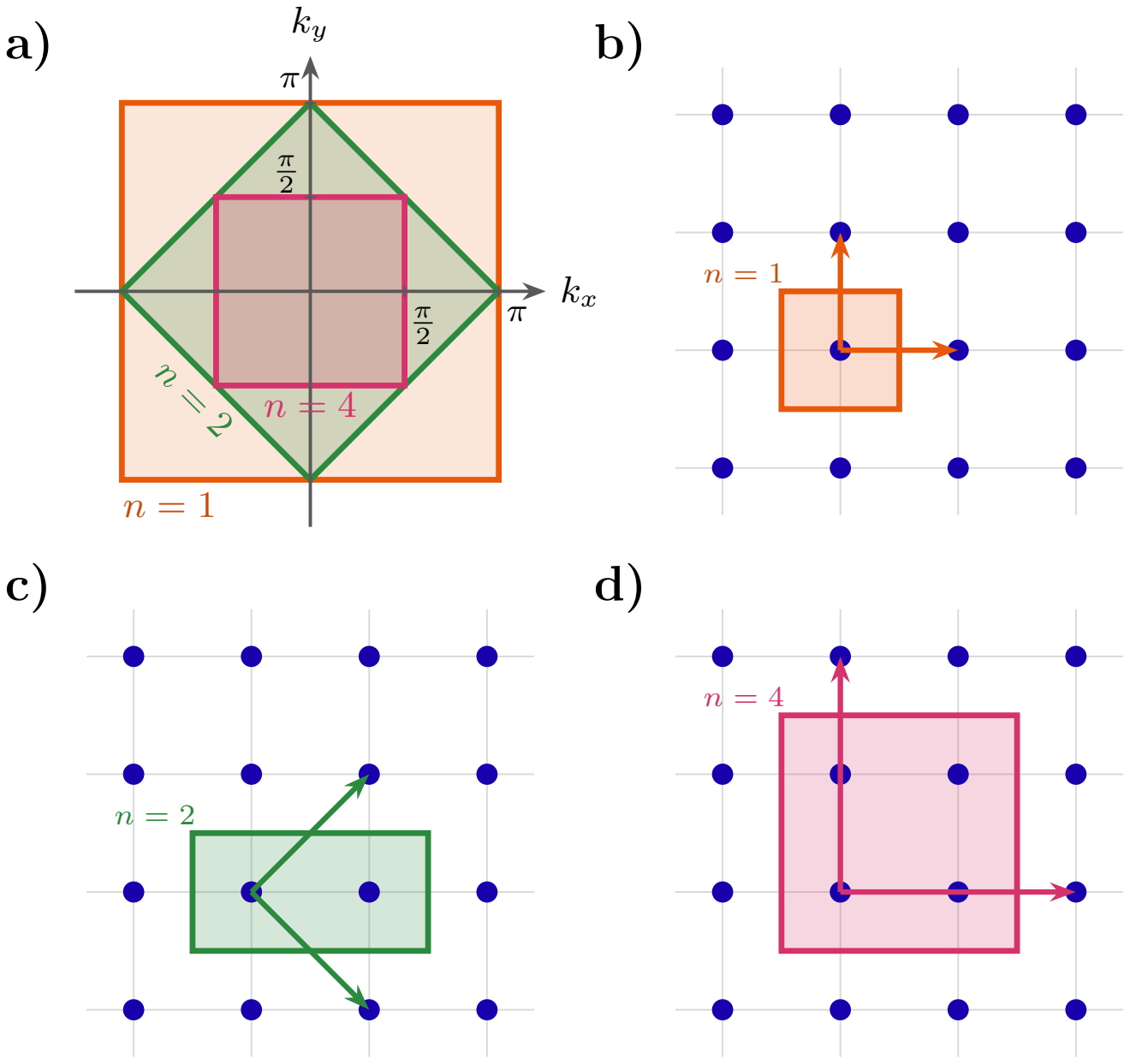

First, the code generates the inequivalent \kktext{-points} of a crystal with $N_c = L^d/n$ unit cells. Currently, our code supports $\kk$-point generation for the one-dimensional chain with arbitrary $n$, and the square lattice with $n = 1, 2, 4$, as depicted in \figref{fig:clusters}, with the associated default hopping matrices given in \appref{app:clusters}. The two-dimensional clusters were chosen to include $(\pi, \pi)$ in their set of mixing momenta, enhancing AFM correlations, a crucial part of Hubbard physics. Their geometries also preserve the $D_4$ symmetry of the square lattice.

% This creates a small subleading error, because time-reversed momenta should have no superconductivity for alpha = beta, but checks against the U = 0 solution passed. There is no error for n = 1, 2, 4 and g = 0 and there is no error (within convergence) for Delta for g > 0 and n = 1, 2.

For $g > 0$, we keep only one point from each $\pm\kk$ pair and include the partner $-\kk$ in the same subspace, hence their contributions to observables carry a factor of $1/2$. A similar weighting strategy is applied to the inequivalent \kktext{-points} obtained via crystalline symmetries. 

At each $\kk$ point, we construct the Hamiltonian in \equref{eq:ham-k} in block-diagonal form, using the symmetries described in \secref{subsec:sym}. The remainder of the procedure depends on whether pairing is present. For $g = 0$, a single dense diagonalization at each $\kk$ point is sufficient. We obtain observables as thermal averages over the eigenstates, summing over \kktext{-points} and normalizing by $N = N_cn$, allowing us to compare results for different $n$.

For $g > 0$, the superconducting order parameter $\Delta$ must satisfy the self-consistency condition of \equref{eq:delta-sc}, so we solve for it iteratively. Starting from a user-supplied guess $\Delta_\text{start}$, we diagonalize the Hamiltonian and evaluate the residual $\Delta - \frac{g}{N}\langle \hat{\Delta} \rangle$. We update $\Delta$ via the secant method, with a fixed-point step $\Delta_\text{new} = \frac{g}{N}\langle \hat{\Delta} \rangle$ for the first iteration. This repeats until the absolute value of the residual is smaller than a user-defined tolerance $\varepsilon_\Delta$. Then, one final diagonalization is performed at the converged $\Delta$, and all observables are computed.

This self-consistent method only guarantees convergence to a local minimum of the free energy. For the original HK model, it was shown that the grand potential may have multiple local minima~\cite{zhaoThermodynamicsExactlySolvable2022}, with one of these minima at $\Delta = 0$ and the other at a finite value. Therefore, we obtain the physical value of $\Delta$ by first performing a full self-consistent calculation starting from a large $\Delta_\text{start} \sim 0.1$, and then comparing the resulting grand potential to the $\Delta = 0$ calculation, at constant $\mu$.

The solver can be efficiently parallelized by leveraging the momentum space decoupling highlighted in \equref{eq:ham-mf-n}: the inequivalent \kktext{-points} can be distributed across multiple threads with no overhead. To preserve this communication-free parallelism, we only compute observables that decompose into a sum of local-in-$\kk$ terms, as this allows each thread to locally compute its contribution to each observable, storing it in a thread-local accumulator. Then, the main thread sums all local contributions and returns the results. Under this constraint, we are still able to compute quantities such as the electron density ${n_e= \frac1N\lang \hat N\rang}$, the hole density $x = 1  - n_e$, the pairing amplitude in \equref{eq:delta-cluster}, the spectral function (\appref{app:spectral}) and the spin susceptibility (\appref{app:spin}).

\section{Results}
\label{sec:results}
We show that the MMHK+SC model on a square lattice recovers key aspects of Hubbard physics, namely a finite FM and diverging AFM spin susceptibilities in the Mott phase, and a suppression of $s$-wave superconductivity for intermediate-to-large $U/t \gtrsim 4$.
In contrast, $d$-wave pairing survives largely intact when the cluster grows, and the phase diagram of the $4$-site cluster already resembles that of the cuprates~\cite{husseyPhenomenologyNormalState2008}, with a superconducting dome next to an antiferromagnetically correlated Mott insulator.

Throughout this section, we consider a square lattice clustered according to \figref{fig:clusters}, with nearest-neighbor (NN) hopping ${t = 1}$ and next-NN (NNN) hopping~$t'$. At half filling ($x = 0$), the one-site cluster ($n = 1$) is a Mott insulator only for $U$ greater than the non-interacting bandwidth $W = 8$~\cite{hatsugaiExactlySolvableModel1992}. For $n > 1$ with $t' = 0$, any $U > 0$ suffices provided the nesting vector $(\pi, \pi)$ belongs to the mixing momenta $\QQ$, as in the clusters used here~\cite{maiTwistingHubbardModel2026} (see also \appref{app:spectral-T0}).
We compute the spin susceptibility of the MMHK model without pairing ($g = 0$), and then the pairing amplitude $\Delta$ and critical temperature $T_c$ using a pairing strength $g = 0.8$, much smaller than the bandwidth. 
The sampling and interpolation scheme for heatmaps is described in \appref{app:heatmaps}.

\subsection{Spin susceptibility}
\label{sec:spin-sus}
We first consider the MMHK model without pairing, and show that the smallest cluster size capturing the short-range FM and AFM correlations of the Hubbard model~\cite{andersonNewApproachTheory1959, schäferTrackingFootprintsSpin2021} is $n = 4$. To this end, we compute the isothermal static spin susceptibility $\chi_s^\text{iso}(\mathbf q)$. This quantity describes the linear response of the system's spins when a weak magnetic field with wave vector $\mathbf q$ is applied at fixed temperature. The full definition and implementation details are provided in \appref{app:spin}.

\begin{figure}[t]
    \centering
    \setlength{\abovecaptionskip}{10pt}
    \includegraphics[width=\linewidth]{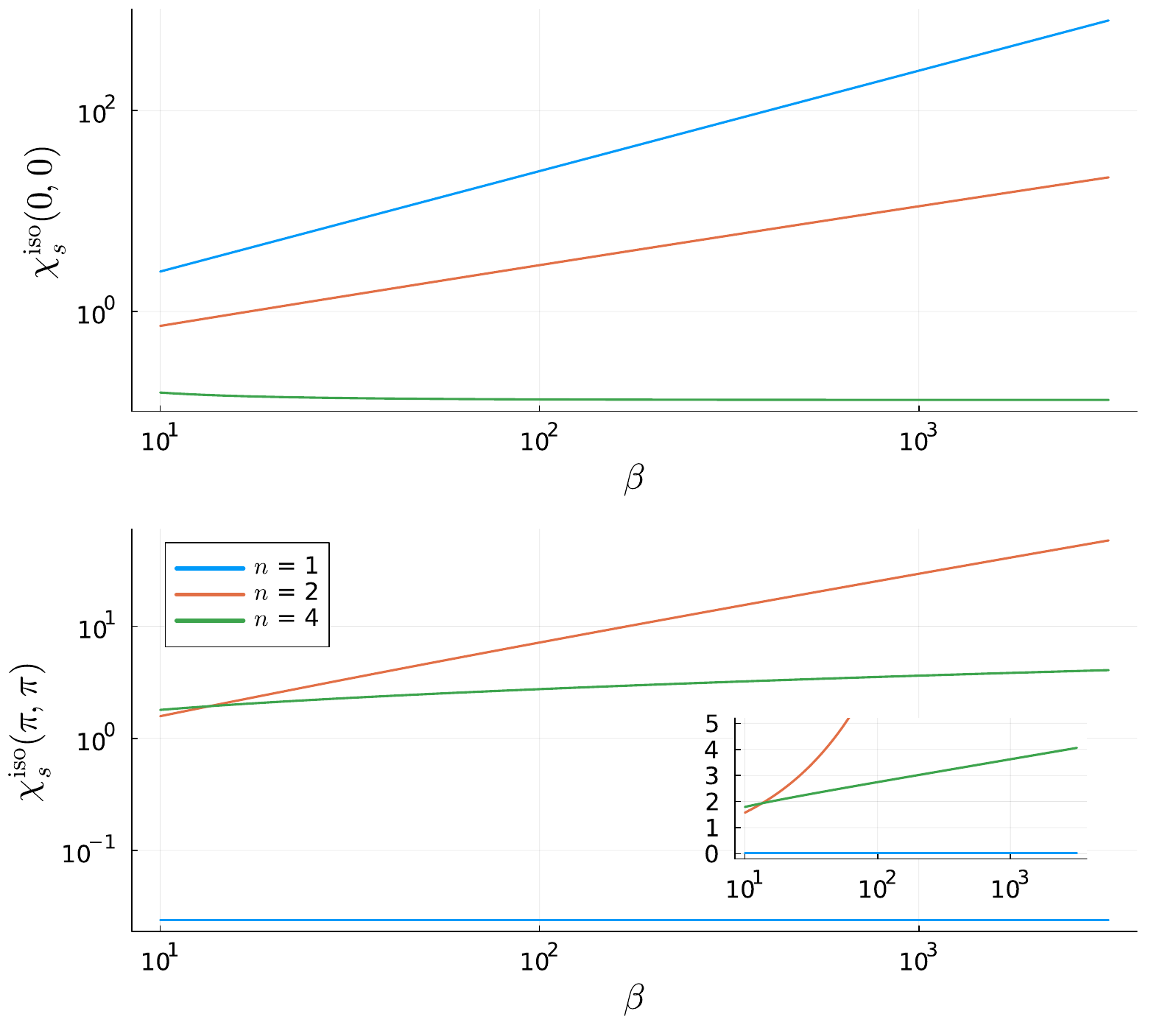}
    \caption{Ferromagnetic (top, $\qq=(0, 0)$) and antiferromagnetic (bottom, $\qq=(\pi,\pi)$) spin susceptibility for the half-filled MMHK model with size $n$ clusters, on a square lattice with NN hopping ${t = 1}$, as a function of the inverse temperature $\beta = 1/T$.\\
    Inset: Same AFM susceptibility data, using semi-log axes instead of log-log.\\ 
    \params{Calculations were performed with $U = 12$ and $L = 2048$; temperature range was chosen to avoid finite-size effects}.}
    \label{fig:spin-sus-res}
\end{figure}

In \figref{fig:spin-sus-res} we plot the spin susceptibility for the FM and AFM wave vectors, ${\qq = (0, 0)}$ and ${\qq = (\pi, \pi)}$, as a function of inverse temperature $\beta = 1/T$, for a large interaction strength ${U = 12}$. 
We observe vastly different responses depending on the number of mixed momenta. For $n = 1$, the FM susceptibility diverges linearly in $\beta$, while the AFM susceptibility remains finite. For $n = 2$, both diverge, consistent with power laws $\beta^\gamma$ with $\gamma \simeq 0.6$. For $n = 4$, the FM susceptibility saturates to a finite value, while the AFM susceptibility remains divergent, albeit logarithmically.

These results are explained by a change in the low-energy landscape of each $\kk$ sector. For $n = 1$, setting $U > W$ forces every momentum to be singly occupied, so an arbitrarily weak magnetic field fully polarizes the system and the FM susceptibility strongly diverges. The AFM response is suppressed due to the destruction of the Fermi surface nesting present in the non-interacting model (\appref{appsub:n1}).
For $n > 1$, in the $U \gg t$ regime, virtual hopping couples the singly occupied orbitals within each $\kk$ sector, and their low-energy coupling can be described by a momentum-dependent Heisenberg model with AFM couplings ${J_{\alpha \beta}(\kk) = 4|t^{\alpha \beta}(\mathbf k)|^2 / U}$, where $t^{\alpha \beta}(\kk)$ is the hopping matrix at $\kk$. At low temperature, most momenta therefore have a small FM and a large AFM response.
Crucially, however, momenta where hopping is small enough, meaning $\beta J(\kk) \lesssim 1$, behave as free moments and contribute equally to both FM and AFM susceptibilities. As $J(\kk)$ increases, the low-temperature FM response is exponentially suppressed to zero while AFM correlations slowly decay as $1/J(\kk)$ (\appref{appsub:n2}).
For $n = 2$, hopping is zero along the entire edge of the rBZ, and both responses share the same divergence (\appref{appsub:n2-2}). For $n = 4$, hopping only vanishes at isolated points on the corners of the rBZ, leading to a finite FM response together with a divergent AFM susceptibility (\appref{appsub:n2-4}).

These three behaviors correspond to different magnetic responses at low temperature. For $n = 1$, the system polarizes ferromagnetically under an infinitesimal uniform field. For $n = 2$, it responds equally to uniform and staggered fields, as a paramagnet of free and decoupled moments would. For $n = 4$, the response singles out the AFM wave vector.
In the Hubbard model, the AFM susceptibility diverges at low temperature while the FM one stays finite~\cite{andersonNewApproachTheory1959,schäferTrackingFootprintsSpin2021}. Of the three clusters, only $n = 4$ reproduces this short-range Hubbard physics.

\subsection{Zero-temperature superconductivity}
\label{subsec:T0-SC}

We now reintroduce pairing ($g > 0$), and observe that $s$-wave superconductivity is suppressed for large $U$ already for a 4-site cluster, while $d$-wave pairing remains robust. This is a hallmark of the Hubbard model, where the local repulsion suppresses on-site pairing, but allows for nearest-neighbor pairs~\cite{raghuSuperconductivityRepulsiveHubbard2010}.

\begin{figure}[t]
    \centering
    \includegraphics[width=\linewidth]{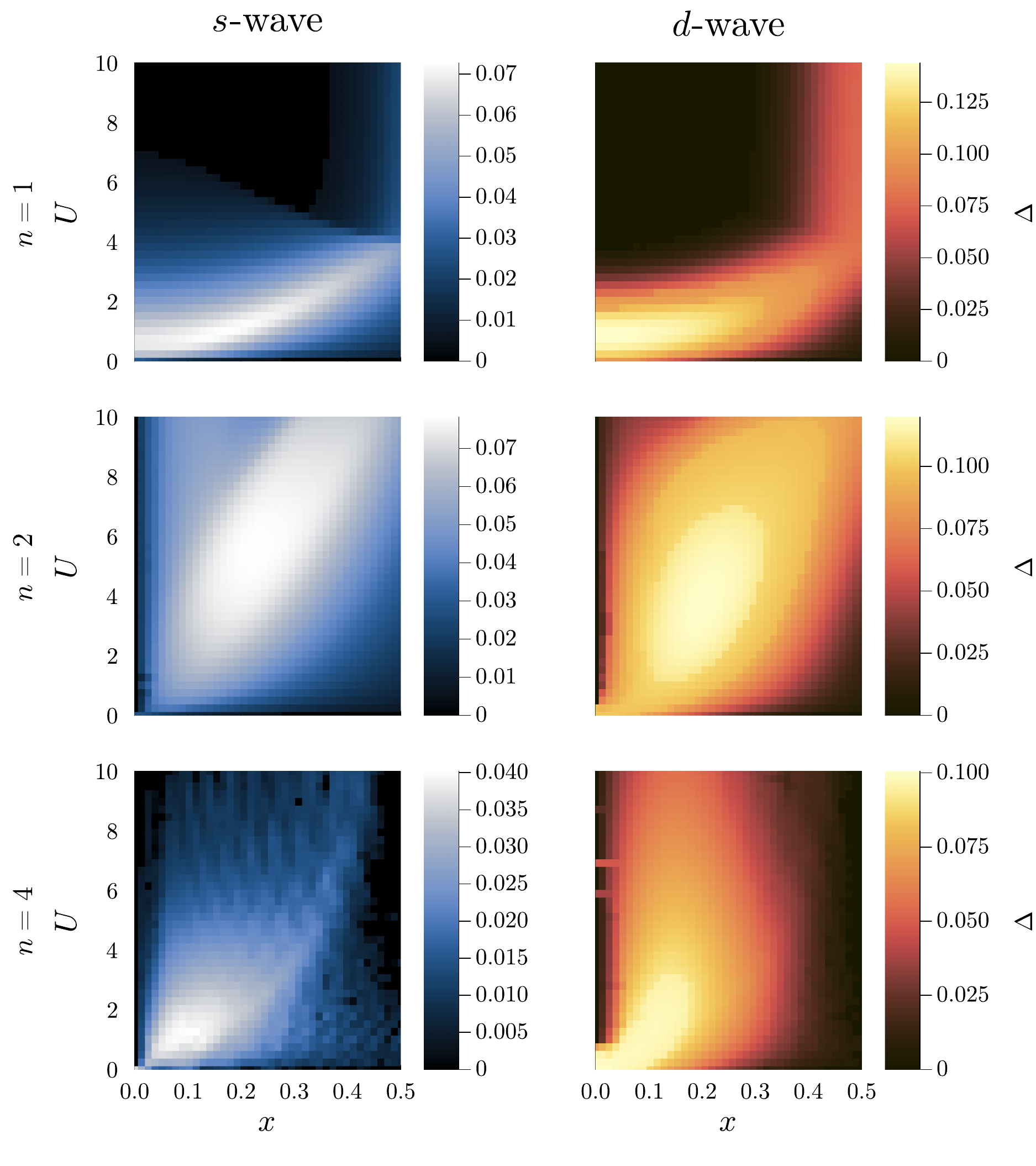}
    \caption{Pairing amplitude $\Delta$ at $T = 0$ for the mean-field MMHK+SC model on a square lattice with NN hopping ${t = 1}$, as a function of hole doping $x$, interaction strength $U$, number of mixed momenta $n$, and pairing symmetry. Note that the color scales in each subplot also show how the maximum pairing changes as a function of $n$. \\
    \params{Calculations were performed with $g = 0.8$. For $n = 1, 2$ we used $L = 512$ and a convergence threshold of $\varepsilon_\Delta = 1 \times 10^{-4}$. For $n = 4$ we used $L = 64$ and $\varepsilon_\Delta = 5 \times 10^{-4}$}.}
    \label{fig:zeroT-delta}
\end{figure}

In \figref{fig:zeroT-delta} we probe how the pairing amplitude $\Delta$ at zero temperature changes as a function of interaction $U$ and hole doping $x$. In the original HK model ($n = 1$), pairing is suppressed as the HK interaction $U$ exceeds~$4$. This follows the $g = 0$ spectral function at zero frequency, $A(0)$: a larger value of $A(0)$ corresponds to larger~$\Delta$~\cite{phillipsExactTheorySuperconductivity2020, zhaoThermodynamicsExactlySolvable2022} (see also \appref{app:spectral-T0}). For the same reason, pairing is strongest at the van Hove singularity, where $A(0)$ peaks. At $U = 0$, this occurs at half filling ($x = 0$). Finite $U$ splits the non-interacting band into two poles, the lower and upper Hubbard bands, respectively corresponding to singly and doubly-occupied \kktext{-points}~\cite{phillipsExactTheorySuperconductivity2020}. This moves the singularity to larger hole doping, staying at quarter filling ($x = 0.5$) for all ${U > 4}$. Finally, $\Delta$ drops abruptly to nearly zero at the edge of the upper band, following the jump of $A(0)$ there. This edge starts at half filling for $U = 8$ and moves to larger hole doping as $U$ decreases: at smaller $U$, the upper band holds more doubly-occupied \kktext{-points}, so more electrons must be removed to empty it.

Increasing the cluster size to $n = 2$ enhances pairing in the intermediate-to-strong coupling regime $U \gtrsim 4$ for every nonzero hole doping in our range, compared to $n = 1$, and moves the maximum of the pairing amplitude $\Delta(x)$, for a fixed $U \gtrsim 4$, from $x \approx 0.5$ to $x \in [0.1, 0.4]$. Therefore, a two-site cluster already qualitatively improves upon the original HK model in modeling a superconductor originating from a doped Mott insulator: pairing is maximal at an intermediate $U$-dependent doping, and making $U$ similar to the non-interacting bandwidth $W = 8$ does not destroy the superconducting state.

Further increasing the cluster to four sites heavily suppresses $s$-wave pairing, with $d$-wave remaining robust: the maximum pairing amplitudes are respectively reduced by $49\%$ and $17\%$ relative to $n=2$. Moreover, increasing $U$ barely affects $\Delta$ in the $d$-wave channel, while making its $s$-wave counterpart quickly vanish. Finally, superconductivity disappears for large hole doping $x\approx 0.5$, similarly to the strongly overdoped regime of cuprates~\cite{husseyPhenomenologyNormalState2008}.

For $n > 1$, a preference for $d$-wave pairing and large AFM correlations emerge together as the cluster grows, showing how momentum mixing approaches the Hubbard response by incorporating short-range correlations~\cite{raghuSuperconductivityRepulsiveHubbard2010}, fixing a crucial limitation of the original HK model. Since $g = 0.8$ is small compared with the bandwidth, the pairing term acts as a weak probe, and $\Delta/g$ can be read as a pairing susceptibility of the Hubbard model in each channel, within our cluster approximation.

\subsection{Finite-temperature superconductivity}
\label{subsec:Tf-SC}
\begin{figure}[t]
    \centering
    \includegraphics[width=\linewidth]{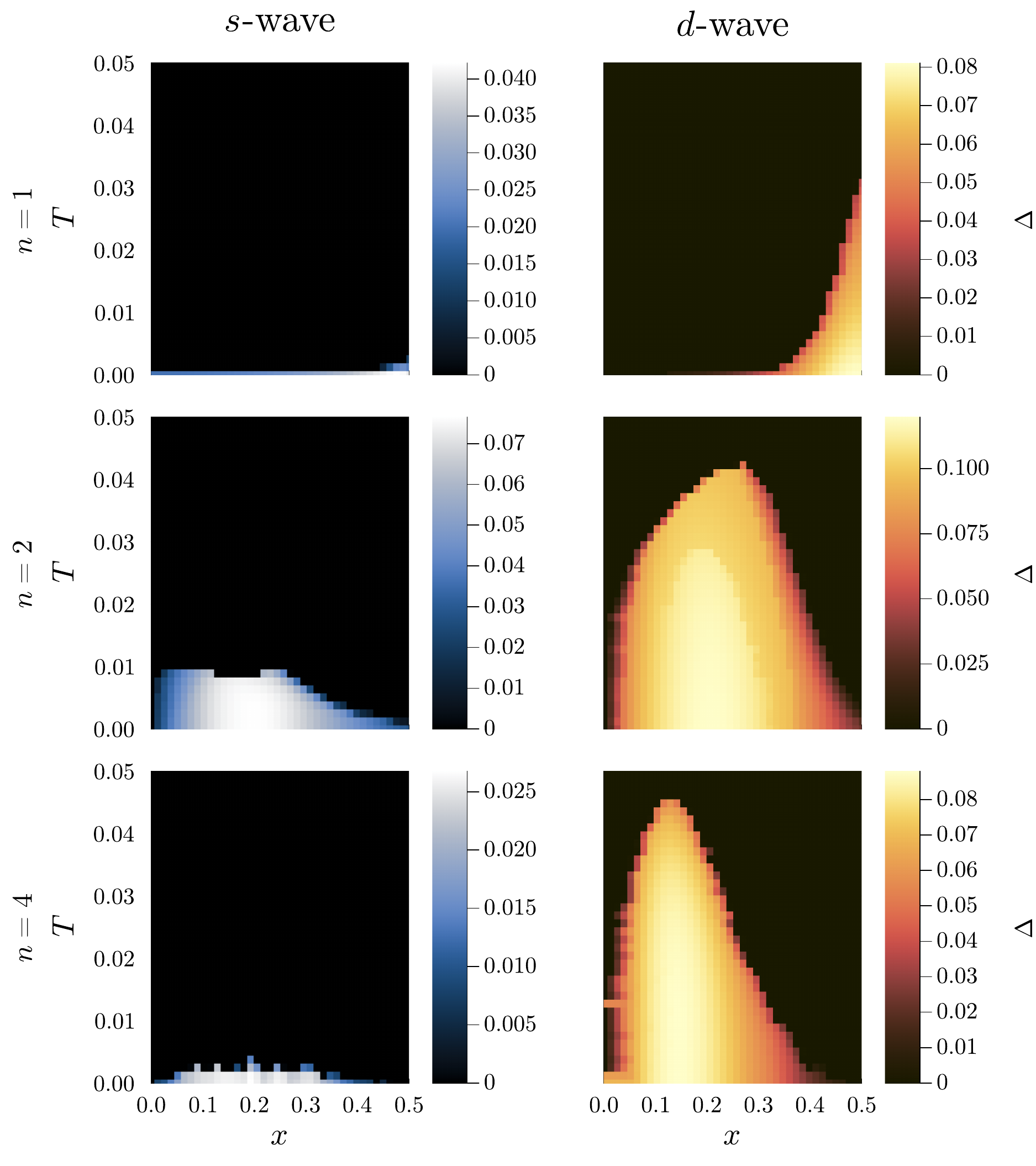}
    \caption{Pairing amplitude $\Delta$ for $U = 4$ for the mean-field MMHK+SC model on a square lattice with NN hopping ${t = 1}$, as a function of hole doping $x$, temperature $T$, number of mixed momenta $n$, and pairing symmetry.\\
    \params{Calculations were performed with $g = 0.8$. For $n = 1, 2$ we used $L = 512$ and a convergence threshold of $\varepsilon_\Delta = 2 \times 10^{-4}$. For $n = 4$ we used $L = 64$ and $\varepsilon_\Delta = 5 \times 10^{-4}$}.}
    \label{fig:delta-U4}
\end{figure}

The difference between $s$- and $d$-wave pairing is even more striking at finite temperature: for the intermediate coupling $U = 4$ calculation of \figref{fig:delta-U4}, the maximum critical temperature is greatly reduced in the $s$-wave channel as the cluster size increases, while monotonically increasing for $d$-wave. Furthermore, the $d$-wave channel develops a clear superconducting dome peaked at $x \approx 0.14$ in the 4-site cluster.

Looking at \figref{fig:delta-U4}, the critical temperature $T_c(x)$ can be read as the highest temperature for which there is pairing. On the $s$-wave side, increasing the cluster to four sites greatly suppresses the critical temperature, another consequence of short-range Hubbard physics. Markedly different, the maximum $T_c$ for $d$-wave increases with cluster size. This happens even as the maximum pairing amplitude decreases (from $n = 2$ to $n = 4$), a distinctly non-BCS behavior that highlights the unconventional nature of superconductivity in the MMHK doped Mott insulator, which was also pointed out for $n = 1$ in Ref.~\cite{phillipsExactTheorySuperconductivity2020}. That said, some BCS-like behavior remains. For instance, a larger $A(0)$ still yields a higher critical temperature, as explored in more detail in \appref{app:spectral-res}.

\begin{figure}[t]
    \centering
    \setlength{\abovecaptionskip}{8pt}
    \includegraphics[width=\linewidth]{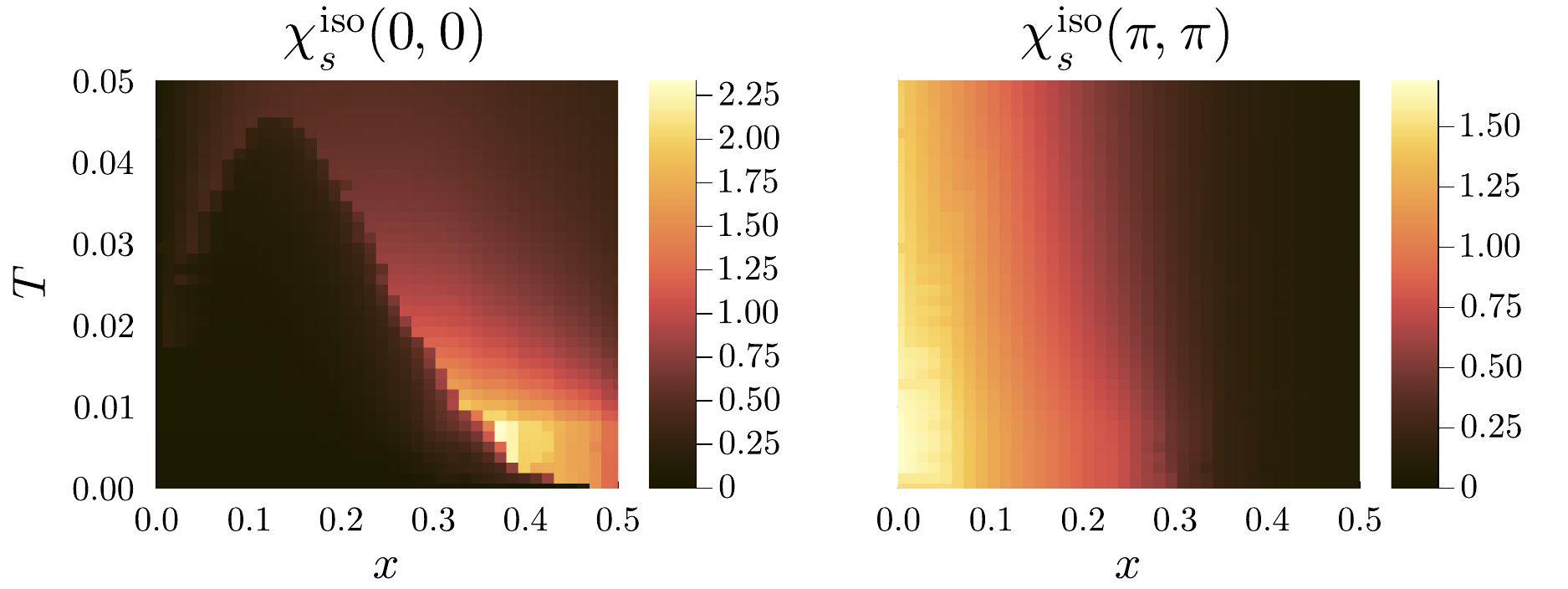}
    \caption{Spin susceptibility $\chi_s^\text{iso}(\qq)$ for $n = 4$, at $\qq = (0, 0)$ and $\qq = (\pi, \pi)$. The method used to prevent divergences as $T \to 0$ due to finite-size effects is detailed in \appref{app:spin}.\\
    \params{Calculations were done with the same parameters of \figref{fig:delta-U4}}.}
    \label{fig:spin-U4}
\end{figure}

Then, focusing on the $n = 4$ system with $d$-wave pairing, we show in \figref{fig:spin-U4} that the system has a large AFM susceptibility at half filling, slowly decreasing with temperature and doping. This large response also persists in the superconducting state, agreeing with predictions for the weak-coupling regime of a conventional $d$-wave BCS superconductor~\cite{bulutWeakcouplingModelSpin1992}: the nodes in the $d$-wave gap allow for AFM spin fluctuations, hence a large AFM spin susceptibility. Conversely, the FM susceptibility is largest at high doping. It is suppressed both by Mottness, which favors AFM order~\cite{andersonNewApproachTheory1959, spalekTJModelThen2007}, and by the singlet nature of Cooper pairs~\cite{bulutWeakcouplingModelSpin1992}, which suppresses ferromagnetic spin fluctuations (dark dome in \figref{fig:spin-U4}).

\begin{figure}[t]
    \centering
    \setlength{\abovecaptionskip}{8pt}
    \includegraphics[width=\linewidth]{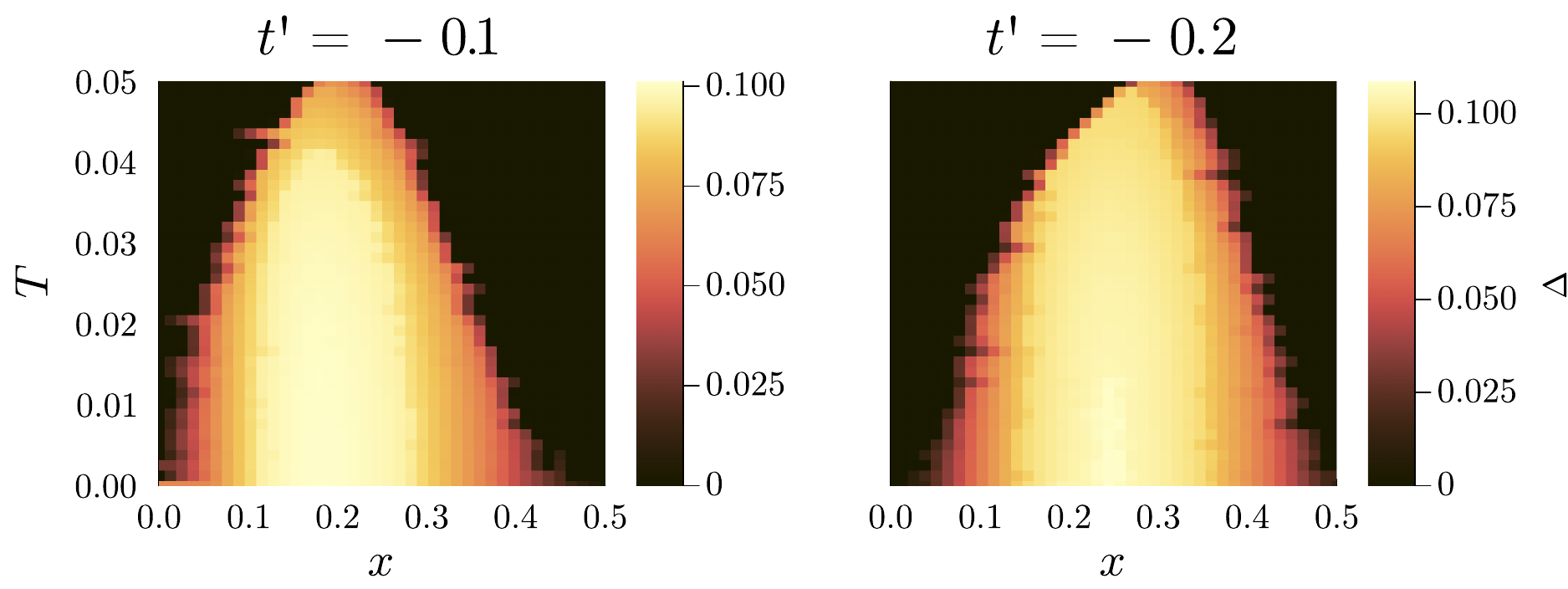}
    \caption{Pairing amplitude $\Delta$ for $n = 4$. There is no pairing for $T > 0.05$, within our resolution.\\
    \params{Calculations were done with the same parameters of \figref{fig:delta-U4}, except for $t'$, which equals $-0.1$ and $-0.2$ in the left and right panels, respectively}.}
    \label{fig:delta-U4-tp}
\end{figure}

In the Hubbard model, a negative NNN hopping $t'$ is known to favor $d$-wave superconductivity, mainly by frustrating the competing charge stripes~\cite{jiangSuperconductivityDopedHubbard2019, simonscollaborationonthemany-electronproblemAbsenceSuperconductivityPure2020, qinHubbardModelComputational2022, xuCoexistenceSuperconductivityPartially2024}, hence we study the $n = 4$ phase diagram for $t' = -0.1$ and $t' = -0.2$. The results shown in \figref{fig:delta-U4-tp} are qualitatively similar to $t' = 0$: the maximum $T_c$ is essentially unchanged, and the dome shifts to larger hole doping, following the maximum of the spectral function (\appref{app:U4}). This weaker effect is expected, since stripes, with periods of about five sites or more~\cite{huangStripeOrderPerspective2018}, cannot form in a $2 \times 2$ cluster.

\section{Conclusion}
\label{sec:conclusion}
We have studied the MMHK model with an added BCS pairing term using a parallel self-consistent exact diagonalization solver, which treats the hopping and interaction exactly and the pairing at mean-field level, at finite temperature.

Already for a $2\times 2$ cluster, this system recovers key features of the Hubbard model on the square lattice: a divergent AFM and finite FM spin susceptibility at half filling, a robust tendency toward $d$-wave pairing, and the suppression of $s$-wave pairing by the strong local repulsion. At intermediate coupling $U/t = 4$, its phase diagram with $d$-wave pairing shows a superconducting dome next to an antiferromagnetically correlated Mott insulator, reminiscent of the cuprates~\cite{husseyPhenomenologyNormalState2008}. These features are absent in the original HK model, showing that momentum mixing is necessary, and a small cluster sufficient, to capture the relevant short-range correlations~\cite{maiTwistingHubbardModel2026}.

We have focused on the low-temperature physics of small clusters, and several directions lie beyond these limits. At fixed cluster size, the solver can probe the high-temperature regime above the dome, which in the Hubbard model hosts the pseudogap and correlated metal phases~\cite{simkovicOriginFatePseudogap2024}, including possible strange-metal behavior, which can be probed through the energy-resolved current response~\cite{patelManybodyEnergyInvariant2022, liuEnergyresolvedCurrentResponse2026} since the paramagnetic current also decouples in momentum space. Restricting to the ground state instead gives access to larger clusters, and with them to insights about the competition between pairing and charge order, such as stripes.

\section{Acknowledgments}
We thank P. Phillips for his encouragement and for reviewing GB's master's thesis, an early version of this work; and P. Mai for fruitful discussions on the spin susceptibility of small clusters in the MMHK model. 
GB acknowledges funding from the Erasmus+: Erasmus Mundus programme of the European Union.
This work was funded by the Natural Sciences and Engineering Research Council of Canada (NSERC), Discovery Grant RGPIN-2026-07726 and Discovery Launch Supplement DGECR-2026-00075, and a 2025-2026 Connaught New Researcher Award from the University of Toronto’s Connaught Fund.
This research was made possible in part through support from Compute Ontario (computeontario.ca) and the Digital Research Alliance of Canada (alliancecan.ca), through the rrg-vcrepel Research Group Resources allocation (RRG 2026).

The authors used Gemini (4 Hydrogen and 4 Neon) for reference finding, manuscript revision, debugging the solver, and implementation of plotting code. All AI-assisted work was directed and independently verified by the authors, who take full responsibility for the content of this paper.

\section{Data availability}

A complete implementation of the self-consistent exact diagonalization solver for the MMHK+SC model used in this work and of the data necessary to reproduce the figures are publicly available~\cite{baos_mmhk_sc_diag}.

\bibliography{ref}

%apsrev4-2.bst 2019-01-14 (MD) hand-edited version of apsrev4-1.bst
%Control: key (0)
%Control: author (72) initials jnrlst
%Control: editor formatted (1) identically to author
%Control: production of article title (-1) disabled
%Control: page (0) single
%Control: year (1) truncated
%Control: production of eprint (0) enabled
\begin{thebibliography}{45}%
\makeatletter
\providecommand \@ifxundefined [1]{%
 \@ifx{#1\undefined}
}%
\providecommand \@ifnum [1]{%
 \ifnum #1\expandafter \@firstoftwo
 \else \expandafter \@secondoftwo
 \fi
}%
\providecommand \@ifx [1]{%
 \ifx #1\expandafter \@firstoftwo
 \else \expandafter \@secondoftwo
 \fi
}%
\providecommand \natexlab [1]{#1}%
\providecommand \enquote  [1]{``#1''}%
\providecommand \bibnamefont  [1]{#1}%
\providecommand \bibfnamefont [1]{#1}%
\providecommand \citenamefont [1]{#1}%
\providecommand \href@noop [0]{\@secondoftwo}%
\providecommand \href [0]{\begingroup \@sanitize@url \@href}%
\providecommand \@href[1]{\@@startlink{#1}\@@href}%
\providecommand \@@href[1]{\endgroup#1\@@endlink}%
\providecommand \@sanitize@url [0]{\catcode `\\12\catcode `\$12\catcode `\&12\catcode `\#12\catcode `\^12\catcode `\_12\catcode `\%12\relax}%
\providecommand \@@startlink[1]{}%
\providecommand \@@endlink[0]{}%
\providecommand \url  [0]{\begingroup\@sanitize@url \@url }%
\providecommand \@url [1]{\endgroup\@href {#1}{\urlprefix }}%
\providecommand \urlprefix  [0]{URL }%
\providecommand \Eprint [0]{\href }%
\providecommand \doibase [0]{https://doi.org/}%
\providecommand \selectlanguage [0]{\@gobble}%
\providecommand \bibinfo  [0]{\@secondoftwo}%
\providecommand \bibfield  [0]{\@secondoftwo}%
\providecommand \translation [1]{[#1]}%
\providecommand \BibitemOpen [0]{}%
\providecommand \bibitemStop [0]{}%
\providecommand \bibitemNoStop [0]{.\EOS\space}%
\providecommand \EOS [0]{\spacefactor3000\relax}%
\providecommand \BibitemShut  [1]{\csname bibitem#1\endcsname}%
\let\auto@bib@innerbib\@empty
%</preamble>
\bibitem [{\citenamefont {S{\'e}n{\'e}chal}\ \emph {et~al.}(2000)\citenamefont {S{\'e}n{\'e}chal}, \citenamefont {Perez},\ and\ \citenamefont {{Pioro-Ladri{\`e}re}}}]{senechalSpectralWeightHubbard2000}%
  \BibitemOpen
  \bibfield  {author} {\bibinfo {author} {\bibfnamefont {D.}~\bibnamefont {S{\'e}n{\'e}chal}}, \bibinfo {author} {\bibfnamefont {D.}~\bibnamefont {Perez}},\ and\ \bibinfo {author} {\bibfnamefont {M.}~\bibnamefont {{Pioro-Ladri{\`e}re}}},\ }\href {https://doi.org/10.1103/PhysRevLett.84.522} {\bibfield  {journal} {\bibinfo  {journal} {Physical Review Letters}\ }\textbf {\bibinfo {volume} {84}},\ \bibinfo {pages} {522} (\bibinfo {year} {2000})}\BibitemShut {NoStop}%
\bibitem [{\citenamefont {Hettler}\ \emph {et~al.}(2000)\citenamefont {Hettler}, \citenamefont {Mukherjee}, \citenamefont {Jarrell},\ and\ \citenamefont {Krishnamurthy}}]{hettlerDynamicalClusterApproximation2000}%
  \BibitemOpen
  \bibfield  {author} {\bibinfo {author} {\bibfnamefont {M.~H.}\ \bibnamefont {Hettler}}, \bibinfo {author} {\bibfnamefont {M.}~\bibnamefont {Mukherjee}}, \bibinfo {author} {\bibfnamefont {M.}~\bibnamefont {Jarrell}},\ and\ \bibinfo {author} {\bibfnamefont {H.~R.}\ \bibnamefont {Krishnamurthy}},\ }\href {https://doi.org/10.1103/PhysRevB.61.12739} {\bibfield  {journal} {\bibinfo  {journal} {Physical Review B}\ }\textbf {\bibinfo {volume} {61}},\ \bibinfo {pages} {12739} (\bibinfo {year} {2000})}\BibitemShut {NoStop}%
\bibitem [{\citenamefont {Kotliar}\ \emph {et~al.}(2001)\citenamefont {Kotliar}, \citenamefont {Savrasov}, \citenamefont {P{\'a}lsson},\ and\ \citenamefont {Biroli}}]{kotliarCellularDynamicalMean2001}%
  \BibitemOpen
  \bibfield  {author} {\bibinfo {author} {\bibfnamefont {G.}~\bibnamefont {Kotliar}}, \bibinfo {author} {\bibfnamefont {S.~Y.}\ \bibnamefont {Savrasov}}, \bibinfo {author} {\bibfnamefont {G.}~\bibnamefont {P{\'a}lsson}},\ and\ \bibinfo {author} {\bibfnamefont {G.}~\bibnamefont {Biroli}},\ }\href {https://doi.org/10.1103/PhysRevLett.87.186401} {\bibfield  {journal} {\bibinfo  {journal} {Physical Review Letters}\ }\textbf {\bibinfo {volume} {87}},\ \bibinfo {pages} {186401} (\bibinfo {year} {2001})}\BibitemShut {NoStop}%
\bibitem [{\citenamefont {Knizia}\ and\ \citenamefont {Chan}(2012)}]{kniziaDensityMatrixEmbedding2012}%
  \BibitemOpen
  \bibfield  {author} {\bibinfo {author} {\bibfnamefont {G.}~\bibnamefont {Knizia}}\ and\ \bibinfo {author} {\bibfnamefont {G.~K.-L.}\ \bibnamefont {Chan}},\ }\href {https://doi.org/10.1103/PhysRevLett.109.186404} {\bibfield  {journal} {\bibinfo  {journal} {Physical Review Letters}\ }\textbf {\bibinfo {volume} {109}},\ \bibinfo {pages} {186404} (\bibinfo {year} {2012})}\BibitemShut {NoStop}%
\bibitem [{\citenamefont {Maier}\ \emph {et~al.}(2005)\citenamefont {Maier}, \citenamefont {Jarrell}, \citenamefont {Pruschke},\ and\ \citenamefont {Hettler}}]{maierQuantumClusterTheories2005}%
  \BibitemOpen
  \bibfield  {author} {\bibinfo {author} {\bibfnamefont {T.}~\bibnamefont {Maier}}, \bibinfo {author} {\bibfnamefont {M.}~\bibnamefont {Jarrell}}, \bibinfo {author} {\bibfnamefont {T.}~\bibnamefont {Pruschke}},\ and\ \bibinfo {author} {\bibfnamefont {M.~H.}\ \bibnamefont {Hettler}},\ }\href {https://doi.org/10.1103/RevModPhys.77.1027} {\bibfield  {journal} {\bibinfo  {journal} {Reviews of Modern Physics}\ }\textbf {\bibinfo {volume} {77}},\ \bibinfo {pages} {1027} (\bibinfo {year} {2005})}\BibitemShut {NoStop}%
\bibitem [{\citenamefont {Hubbard}(1963)}]{hubbardElectronCorrelationsNarrow1963}%
  \BibitemOpen
  \bibfield  {author} {\bibinfo {author} {\bibfnamefont {J.}~\bibnamefont {Hubbard}},\ }\href {https://doi.org/10.1098/rspa.1963.0204} {\bibfield  {journal} {\bibinfo  {journal} {Proceedings of the Royal Society of London. A. Mathematical and Physical Sciences}\ }\textbf {\bibinfo {volume} {276}},\ \bibinfo {pages} {238} (\bibinfo {year} {1963})}\BibitemShut {NoStop}%
\bibitem [{\citenamefont {Lee}\ \emph {et~al.}(2006)\citenamefont {Lee}, \citenamefont {Nagaosa},\ and\ \citenamefont {Wen}}]{leeDopingMottInsulator2006}%
  \BibitemOpen
  \bibfield  {author} {\bibinfo {author} {\bibfnamefont {P.~A.}\ \bibnamefont {Lee}}, \bibinfo {author} {\bibfnamefont {N.}~\bibnamefont {Nagaosa}},\ and\ \bibinfo {author} {\bibfnamefont {X.-G.}\ \bibnamefont {Wen}},\ }\href {https://doi.org/10.1103/RevModPhys.78.17} {\bibfield  {journal} {\bibinfo  {journal} {Reviews of Modern Physics}\ }\textbf {\bibinfo {volume} {78}},\ \bibinfo {pages} {17} (\bibinfo {year} {2006})}\BibitemShut {NoStop}%
\bibitem [{\citenamefont {Arovas}\ \emph {et~al.}(2022)\citenamefont {Arovas}, \citenamefont {Berg}, \citenamefont {Kivelson},\ and\ \citenamefont {Raghu}}]{arovasHubbardModel2022}%
  \BibitemOpen
  \bibfield  {author} {\bibinfo {author} {\bibfnamefont {D.~P.}\ \bibnamefont {Arovas}}, \bibinfo {author} {\bibfnamefont {E.}~\bibnamefont {Berg}}, \bibinfo {author} {\bibfnamefont {S.~A.}\ \bibnamefont {Kivelson}},\ and\ \bibinfo {author} {\bibfnamefont {S.}~\bibnamefont {Raghu}},\ }\href {https://doi.org/10.1146/annurev-conmatphys-031620-102024} {\bibfield  {journal} {\bibinfo  {journal} {Annual Review of Condensed Matter Physics}\ }\textbf {\bibinfo {volume} {13}},\ \bibinfo {pages} {239} (\bibinfo {year} {2022})}\BibitemShut {NoStop}%
\bibitem [{\citenamefont {Xu}\ \emph {et~al.}(2024)\citenamefont {Xu}, \citenamefont {Chung}, \citenamefont {Qin}, \citenamefont {Schollw{\"o}ck}, \citenamefont {White},\ and\ \citenamefont {Zhang}}]{xuCoexistenceSuperconductivityPartially2024}%
  \BibitemOpen
  \bibfield  {author} {\bibinfo {author} {\bibfnamefont {H.}~\bibnamefont {Xu}}, \bibinfo {author} {\bibfnamefont {C.-M.}\ \bibnamefont {Chung}}, \bibinfo {author} {\bibfnamefont {M.}~\bibnamefont {Qin}}, \bibinfo {author} {\bibfnamefont {U.}~\bibnamefont {Schollw{\"o}ck}}, \bibinfo {author} {\bibfnamefont {S.~R.}\ \bibnamefont {White}},\ and\ \bibinfo {author} {\bibfnamefont {S.}~\bibnamefont {Zhang}},\ }\href {https://doi.org/10.1126/science.adh7691} {\bibfield  {journal} {\bibinfo  {journal} {Science}\ }\textbf {\bibinfo {volume} {384}},\ \bibinfo {pages} {eadh7691} (\bibinfo {year} {2024})}\BibitemShut {NoStop}%
\bibitem [{\citenamefont {Roth}\ \emph {et~al.}(2025)\citenamefont {Roth}, \citenamefont {Chen}, \citenamefont {Sengupta},\ and\ \citenamefont {Georges}}]{rothSuperconductivityTwodimensionalHubbard2025}%
  \BibitemOpen
  \bibfield  {author} {\bibinfo {author} {\bibfnamefont {C.}~\bibnamefont {Roth}}, \bibinfo {author} {\bibfnamefont {A.}~\bibnamefont {Chen}}, \bibinfo {author} {\bibfnamefont {A.}~\bibnamefont {Sengupta}},\ and\ \bibinfo {author} {\bibfnamefont {A.}~\bibnamefont {Georges}},\ }\href {https://doi.org/10.48550/arXiv.2511.07566} {\bibinfo {title} {Superconductivity in the two-dimensional {{Hubbard}} model revealed by neural quantum states}} (\bibinfo {year} {2025}),\ \Eprint {https://arxiv.org/abs/2511.07566} {arXiv:2511.07566} \BibitemShut {NoStop}%
\bibitem [{\citenamefont {Hatsugai}\ and\ \citenamefont {Kohmoto}(1992)}]{hatsugaiExactlySolvableModel1992}%
  \BibitemOpen
  \bibfield  {author} {\bibinfo {author} {\bibfnamefont {Y.}~\bibnamefont {Hatsugai}}\ and\ \bibinfo {author} {\bibfnamefont {M.}~\bibnamefont {Kohmoto}},\ }\href {https://doi.org/10.1143/JPSJ.61.2056} {\bibfield  {journal} {\bibinfo  {journal} {Journal of the Physical Society of Japan}\ }\textbf {\bibinfo {volume} {61}},\ \bibinfo {pages} {2056} (\bibinfo {year} {1992})}\BibitemShut {NoStop}%
\bibitem [{\citenamefont {Phillips}\ \emph {et~al.}(2020)\citenamefont {Phillips}, \citenamefont {Yeo},\ and\ \citenamefont {Huang}}]{phillipsExactTheorySuperconductivity2020}%
  \BibitemOpen
  \bibfield  {author} {\bibinfo {author} {\bibfnamefont {P.~W.}\ \bibnamefont {Phillips}}, \bibinfo {author} {\bibfnamefont {L.}~\bibnamefont {Yeo}},\ and\ \bibinfo {author} {\bibfnamefont {E.~W.}\ \bibnamefont {Huang}},\ }\href {https://doi.org/10.1038/s41567-020-0988-4} {\bibfield  {journal} {\bibinfo  {journal} {Nature Physics}\ }\textbf {\bibinfo {volume} {16}},\ \bibinfo {pages} {1175} (\bibinfo {year} {2020})}\BibitemShut {NoStop}%
\bibitem [{\citenamefont {Mai}\ \emph {et~al.}(2026)\citenamefont {Mai}, \citenamefont {Zhao}, \citenamefont {Tenkila}, \citenamefont {Hackner}, \citenamefont {Kush}, \citenamefont {Pan},\ and\ \citenamefont {Phillips}}]{maiTwistingHubbardModel2026}%
  \BibitemOpen
  \bibfield  {author} {\bibinfo {author} {\bibfnamefont {P.}~\bibnamefont {Mai}}, \bibinfo {author} {\bibfnamefont {J.}~\bibnamefont {Zhao}}, \bibinfo {author} {\bibfnamefont {G.}~\bibnamefont {Tenkila}}, \bibinfo {author} {\bibfnamefont {N.~A.}\ \bibnamefont {Hackner}}, \bibinfo {author} {\bibfnamefont {D.}~\bibnamefont {Kush}}, \bibinfo {author} {\bibfnamefont {D.}~\bibnamefont {Pan}},\ and\ \bibinfo {author} {\bibfnamefont {P.~W.}\ \bibnamefont {Phillips}},\ }\href {https://doi.org/10.1038/s41567-025-03095-1} {\bibfield  {journal} {\bibinfo  {journal} {Nature Physics}\ }\textbf {\bibinfo {volume} {22}},\ \bibinfo {pages} {81} (\bibinfo {year} {2026})}\BibitemShut {NoStop}%
\bibitem [{\citenamefont {Mai}\ and\ \citenamefont {Phillips}(2026)}]{maiGreenfunctionZerosEncode2026}%
  \BibitemOpen
  \bibfield  {author} {\bibinfo {author} {\bibfnamefont {P.}~\bibnamefont {Mai}}\ and\ \bibinfo {author} {\bibfnamefont {P.~W.}\ \bibnamefont {Phillips}},\ }\href {https://doi.org/10.48550/arXiv.2609.00124} {\bibinfo {title} {Green-function {{Zeros Encode Competing Mott}} and {{Charge}}-ordering {{Scales}}}} (\bibinfo {year} {2026}),\ \Eprint {https://arxiv.org/abs/2609.00124} {arXiv:2609.00124 [cond-mat.str-el]} \BibitemShut {NoStop}%
\bibitem [{\citenamefont {Zhou}\ \emph {et~al.}(2026)\citenamefont {Zhou}, \citenamefont {Yang}, \citenamefont {Liu}, \citenamefont {Shi},\ and\ \citenamefont {Meng}}]{zhouTrackingUnconventionalSuperconductivity2026}%
  \BibitemOpen
  \bibfield  {author} {\bibinfo {author} {\bibfnamefont {X.}~\bibnamefont {Zhou}}, \bibinfo {author} {\bibfnamefont {F.}~\bibnamefont {Yang}}, \bibinfo {author} {\bibfnamefont {M.}~\bibnamefont {Liu}}, \bibinfo {author} {\bibfnamefont {Y.}~\bibnamefont {Shi}},\ and\ \bibinfo {author} {\bibfnamefont {S.}~\bibnamefont {Meng}},\ }\href {https://doi.org/10.48550/arXiv.2603.24977} {\bibinfo {title} {Tracking unconventional superconductivity in the presence of strongly correlated {{Fermi}} arcs}} (\bibinfo {year} {2026}),\ \Eprint {https://arxiv.org/abs/2603.24977} {arXiv:2603.24977 [cond-mat.supr-con]} \BibitemShut {NoStop}%
\bibitem [{\citenamefont {Hahn}\ and\ \citenamefont {Geilhufe}(2026)}]{hahnMultibandSuperconductivityExactly2026}%
  \BibitemOpen
  \bibfield  {author} {\bibinfo {author} {\bibfnamefont {N.}~\bibnamefont {Hahn}}\ and\ \bibinfo {author} {\bibfnamefont {R.~M.}\ \bibnamefont {Geilhufe}},\ }\href {https://doi.org/10.48550/arXiv.2605.13259} {\bibinfo {title} {Multiband {{Superconductivity}} in the {{Exactly Solvable Hatsugai-Kohmoto Model}}}} (\bibinfo {year} {2026}),\ \Eprint {https://arxiv.org/abs/2605.13259} {arXiv:2605.13259 [cond-mat.supr-con]} \BibitemShut {NoStop}%
\bibitem [{\citenamefont {Desort}\ \emph {et~al.}(2026)\citenamefont {Desort}, \citenamefont {Simon}, \citenamefont {Goerbig},\ and\ \citenamefont {Morice}}]{desortManybodyBerryCurvatures2026}%
  \BibitemOpen
  \bibfield  {author} {\bibinfo {author} {\bibfnamefont {T.}~\bibnamefont {Desort}}, \bibinfo {author} {\bibfnamefont {F.}~\bibnamefont {Simon}}, \bibinfo {author} {\bibfnamefont {M.~O.}\ \bibnamefont {Goerbig}},\ and\ \bibinfo {author} {\bibfnamefont {C.}~\bibnamefont {Morice}},\ }\href {https://doi.org/10.48550/arXiv.2612.26848} {\bibinfo {title} {Many-body {{Berry}} curvatures in {{Hatsugai-Kohmoto}} systems}} (\bibinfo {year} {2026}),\ \Eprint {https://arxiv.org/abs/2612.26848} {arXiv:2612.26848 [cond-mat.mes-hall]} \BibitemShut {NoStop}%
\bibitem [{\citenamefont {Bai}\ and\ \citenamefont {Phillips}(2025)}]{baiProofThatMomentum2025}%
  \BibitemOpen
  \bibfield  {author} {\bibinfo {author} {\bibfnamefont {Y.}~\bibnamefont {Bai}}\ and\ \bibinfo {author} {\bibfnamefont {P.~W.}\ \bibnamefont {Phillips}},\ }\href {https://doi.org/10.48550/arXiv.2512.03148} {\bibinfo {title} {Proof that {{Momentum Mixing Hatsugai Kohmoto}} equals the {{Twisted Hubbard Model}}}} (\bibinfo {year} {2025}),\ \Eprint {https://arxiv.org/abs/2512.03148} {arXiv:2512.03148} \BibitemShut {NoStop}%
\bibitem [{\citenamefont {{Manning-Coe}}\ and\ \citenamefont {Bradlyn}(2026)}]{manning-coeDecomposingMomentumScales2026}%
  \BibitemOpen
  \bibfield  {author} {\bibinfo {author} {\bibfnamefont {D.}~\bibnamefont {{Manning-Coe}}}\ and\ \bibinfo {author} {\bibfnamefont {B.}~\bibnamefont {Bradlyn}},\ }\href {https://doi.org/10.48550/arXiv.2604.06588} {\bibinfo {title} {Decomposing momentum scales in the {{Hubbard Model}}: {{From Hatsugai-Kohmoto}} to {{Aubry-Andr\'e}}}} (\bibinfo {year} {2026}),\ \Eprint {https://arxiv.org/abs/2604.06588} {arXiv:2604.06588 [cond-mat.str-el]} \BibitemShut {NoStop}%
\bibitem [{\citenamefont {Gros}(1992)}]{grosBoundaryConditionIntegration1992}%
  \BibitemOpen
  \bibfield  {author} {\bibinfo {author} {\bibfnamefont {C.}~\bibnamefont {Gros}},\ }\href {https://doi.org/10.1007/BF01323728} {\bibfield  {journal} {\bibinfo  {journal} {Zeitschrift f\"ur Physik B Condensed Matter}\ }\textbf {\bibinfo {volume} {86}},\ \bibinfo {pages} {359} (\bibinfo {year} {1992})}\BibitemShut {NoStop}%
\bibitem [{\citenamefont {Gros}(1996)}]{grosControlFinitesizeCorrections1996}%
  \BibitemOpen
  \bibfield  {author} {\bibinfo {author} {\bibfnamefont {C.}~\bibnamefont {Gros}},\ }\href {https://doi.org/10.1103/PhysRevB.53.6865} {\bibfield  {journal} {\bibinfo  {journal} {Physical Review B}\ }\textbf {\bibinfo {volume} {53}},\ \bibinfo {pages} {6865} (\bibinfo {year} {1996})}\BibitemShut {NoStop}%
\bibitem [{\citenamefont {Lin}\ \emph {et~al.}(2001)\citenamefont {Lin}, \citenamefont {Zong},\ and\ \citenamefont {Ceperley}}]{linTwistaveragedBoundaryConditions2001}%
  \BibitemOpen
  \bibfield  {author} {\bibinfo {author} {\bibfnamefont {C.}~\bibnamefont {Lin}}, \bibinfo {author} {\bibfnamefont {F.~H.}\ \bibnamefont {Zong}},\ and\ \bibinfo {author} {\bibfnamefont {D.~M.}\ \bibnamefont {Ceperley}},\ }\href {https://doi.org/10.1103/PhysRevE.64.016702} {\bibfield  {journal} {\bibinfo  {journal} {Physical Review E}\ }\textbf {\bibinfo {volume} {64}},\ \bibinfo {pages} {016702} (\bibinfo {year} {2001})}\BibitemShut {NoStop}%
\bibitem [{\citenamefont {Heinrich}\ \emph {et~al.}(2026)\citenamefont {Heinrich}, \citenamefont {R{\"u}ckriegel},\ and\ \citenamefont {Kopietz}}]{heinrichFermionCondensationGeneralized2026a}%
  \BibitemOpen
  \bibfield  {author} {\bibinfo {author} {\bibfnamefont {J.}~\bibnamefont {Heinrich}}, \bibinfo {author} {\bibfnamefont {A.}~\bibnamefont {R{\"u}ckriegel}},\ and\ \bibinfo {author} {\bibfnamefont {P.}~\bibnamefont {Kopietz}},\ }\href {https://doi.org/10.1103/fknf-gr8l} {\bibfield  {journal} {\bibinfo  {journal} {Physical Review B}\ }\textbf {\bibinfo {volume} {114}},\ \bibinfo {pages} {185105} (\bibinfo {year} {2026})}\BibitemShut {NoStop}%
\bibitem [{\citenamefont {Anderson}\ and\ \citenamefont {Haldane}(2001)}]{andersonSymmetriesFermionFluids2001}%
  \BibitemOpen
  \bibfield  {author} {\bibinfo {author} {\bibfnamefont {P.~W.}\ \bibnamefont {Anderson}}\ and\ \bibinfo {author} {\bibfnamefont {F.~D.~M.}\ \bibnamefont {Haldane}},\ }\href {https://doi.org/10.1023/A:1010324912515} {\bibfield  {journal} {\bibinfo  {journal} {Journal of Statistical Physics}\ }\textbf {\bibinfo {volume} {103}},\ \bibinfo {pages} {425} (\bibinfo {year} {2001})}\BibitemShut {NoStop}%
\bibitem [{\citenamefont {Huang}\ \emph {et~al.}(2022)\citenamefont {Huang}, \citenamefont {Nave},\ and\ \citenamefont {Phillips}}]{huangDiscreteSymmetryBreaking2022}%
  \BibitemOpen
  \bibfield  {author} {\bibinfo {author} {\bibfnamefont {E.~W.}\ \bibnamefont {Huang}}, \bibinfo {author} {\bibfnamefont {G.~L.}\ \bibnamefont {Nave}},\ and\ \bibinfo {author} {\bibfnamefont {P.~W.}\ \bibnamefont {Phillips}},\ }\href {https://doi.org/10.1038/s41567-022-01529-8} {\bibfield  {journal} {\bibinfo  {journal} {Nature Physics}\ }\textbf {\bibinfo {volume} {18}},\ \bibinfo {pages} {511} (\bibinfo {year} {2022})}\BibitemShut {NoStop}%
\bibitem [{\citenamefont {Zhao}\ \emph {et~al.}(2023)\citenamefont {Zhao}, \citenamefont {La~Nave},\ and\ \citenamefont {Phillips}}]{zhaoProofStableFixed2023a}%
  \BibitemOpen
  \bibfield  {author} {\bibinfo {author} {\bibfnamefont {J.}~\bibnamefont {Zhao}}, \bibinfo {author} {\bibfnamefont {G.}~\bibnamefont {La~Nave}},\ and\ \bibinfo {author} {\bibfnamefont {P.~W.}\ \bibnamefont {Phillips}},\ }\href {https://doi.org/10.1103/PhysRevB.108.165135} {\bibfield  {journal} {\bibinfo  {journal} {Physical Review B}\ }\textbf {\bibinfo {volume} {108}},\ \bibinfo {pages} {165135} (\bibinfo {year} {2023})}\BibitemShut {NoStop}%
\bibitem [{\citenamefont {Zhao}\ \emph {et~al.}(2022)\citenamefont {Zhao}, \citenamefont {Yeo}, \citenamefont {Huang},\ and\ \citenamefont {Phillips}}]{zhaoThermodynamicsExactlySolvable2022}%
  \BibitemOpen
  \bibfield  {author} {\bibinfo {author} {\bibfnamefont {J.}~\bibnamefont {Zhao}}, \bibinfo {author} {\bibfnamefont {L.}~\bibnamefont {Yeo}}, \bibinfo {author} {\bibfnamefont {E.~W.}\ \bibnamefont {Huang}},\ and\ \bibinfo {author} {\bibfnamefont {P.~W.}\ \bibnamefont {Phillips}},\ }\href {https://doi.org/10.1103/PhysRevB.105.184509} {\bibfield  {journal} {\bibinfo  {journal} {Physical Review B}\ }\textbf {\bibinfo {volume} {105}},\ \bibinfo {pages} {184509} (\bibinfo {year} {2022})}\BibitemShut {NoStop}%
\bibitem [{\citenamefont {Ibrahim}\ \emph {et~al.}(2026)\citenamefont {Ibrahim}, \citenamefont {Mai},\ and\ \citenamefont {Phillips}}]{ibrahimSpinchargeSeparation1d2026}%
  \BibitemOpen
  \bibfield  {author} {\bibinfo {author} {\bibfnamefont {A.}~\bibnamefont {Ibrahim}}, \bibinfo {author} {\bibfnamefont {P.}~\bibnamefont {Mai}},\ and\ \bibinfo {author} {\bibfnamefont {P.~W.}\ \bibnamefont {Phillips}},\ }\href {https://doi.org/10.48550/arXiv.2612.04476} {\bibinfo {title} {Spin-charge separation in 1d {{Momentum-Mixing Hatsugai-Kohmoto}}}} (\bibinfo {year} {2026}),\ \Eprint {https://arxiv.org/abs/2612.04476} {arXiv:2612.04476 [cond-mat.str-el]} \BibitemShut {NoStop}%
\bibitem [{\citenamefont {Anderson}(1987)}]{andersonResonatingValenceBond1987}%
  \BibitemOpen
  \bibfield  {author} {\bibinfo {author} {\bibfnamefont {P.~W.}\ \bibnamefont {Anderson}},\ }\href {https://doi.org/10.1126/science.235.4793.1196} {\bibfield  {journal} {\bibinfo  {journal} {Science}\ }\textbf {\bibinfo {volume} {235}},\ \bibinfo {pages} {1196} (\bibinfo {year} {1987})}\BibitemShut {NoStop}%
\bibitem [{\citenamefont {Qin}\ \emph {et~al.}(2022)\citenamefont {Qin}, \citenamefont {Sch{\"a}fer}, \citenamefont {Andergassen}, \citenamefont {Corboz},\ and\ \citenamefont {Gull}}]{qinHubbardModelComputational2022}%
  \BibitemOpen
  \bibfield  {author} {\bibinfo {author} {\bibfnamefont {M.}~\bibnamefont {Qin}}, \bibinfo {author} {\bibfnamefont {T.}~\bibnamefont {Sch{\"a}fer}}, \bibinfo {author} {\bibfnamefont {S.}~\bibnamefont {Andergassen}}, \bibinfo {author} {\bibfnamefont {P.}~\bibnamefont {Corboz}},\ and\ \bibinfo {author} {\bibfnamefont {E.}~\bibnamefont {Gull}},\ }\href {https://doi.org/10.1146/annurev-conmatphys-090921-033948} {\bibfield  {journal} {\bibinfo  {journal} {Annual Review of Condensed Matter Physics}\ }\textbf {\bibinfo {volume} {13}},\ \bibinfo {pages} {275} (\bibinfo {year} {2022})}\BibitemShut {NoStop}%
\bibitem [{\citenamefont {Botelho}(2026)}]{baos_mmhk_sc_diag}%
  \BibitemOpen
  \bibfield  {author} {\bibinfo {author} {\bibfnamefont {G.}~\bibnamefont {Botelho}},\ }\href {https://github.com/guilhermebaos/MMHK-SC-Diag} {\bibinfo {title} {{MMHK-SC-Diag}}} (\bibinfo {year} {2026})\BibitemShut {NoStop}%
\bibitem [{\citenamefont {Hussey}(2008)}]{husseyPhenomenologyNormalState2008}%
  \BibitemOpen
  \bibfield  {author} {\bibinfo {author} {\bibfnamefont {N.~E.}\ \bibnamefont {Hussey}},\ }\href {https://doi.org/10.1088/0953-8984/20/12/123201} {\bibfield  {journal} {\bibinfo  {journal} {Journal of Physics: Condensed Matter}\ }\textbf {\bibinfo {volume} {20}},\ \bibinfo {pages} {123201} (\bibinfo {year} {2008})}\BibitemShut {NoStop}%
\bibitem [{\citenamefont {Bruus}\ and\ \citenamefont {Flensberg}(2004)}]{bruusManyBodyQuantum2004}%
  \BibitemOpen
  \bibfield  {author} {\bibinfo {author} {\bibfnamefont {H.}~\bibnamefont {Bruus}}\ and\ \bibinfo {author} {\bibfnamefont {K.}~\bibnamefont {Flensberg}},\ }\href {https://doi.org/10.1093/oso/9780198566335.001.0001} {\emph {\bibinfo {title} {Many--Body Quantum Theory in Condensed Matter Physics: An Introduction}}}\ (\bibinfo  {publisher} {Oxford University Press},\ \bibinfo {year} {2004})\ Chap.\ \bibinfo {chapter} {4,6,18}\BibitemShut {NoStop}%
\bibitem [{\citenamefont {Anderson}(1959)}]{andersonNewApproachTheory1959}%
  \BibitemOpen
  \bibfield  {author} {\bibinfo {author} {\bibfnamefont {P.~W.}\ \bibnamefont {Anderson}},\ }\href {https://doi.org/10.1103/PhysRev.115.2} {\bibfield  {journal} {\bibinfo  {journal} {Physical Review}\ }\textbf {\bibinfo {volume} {115}},\ \bibinfo {pages} {2} (\bibinfo {year} {1959})}\BibitemShut {NoStop}%
\bibitem [{\citenamefont {Sch{\"a}fer}\ \emph {et~al.}(2021)\citenamefont {Sch{\"a}fer}, \citenamefont {Wentzell}, \citenamefont {{\v S}imkovic}, \citenamefont {He}, \citenamefont {Hille}, \citenamefont {Klett}, \citenamefont {Eckhardt}, \citenamefont {Arzhang}, \citenamefont {Harkov}, \citenamefont {Le~R{\'e}gent}, \citenamefont {Kirsch}, \citenamefont {Wang}, \citenamefont {Kim}, \citenamefont {Kozik}, \citenamefont {Stepanov}, \citenamefont {Kauch}, \citenamefont {Andergassen}, \citenamefont {Hansmann}, \citenamefont {Rohe}, \citenamefont {Vilk}, \citenamefont {LeBlanc}, \citenamefont {Zhang}, \citenamefont {Tremblay}, \citenamefont {Ferrero}, \citenamefont {Parcollet},\ and\ \citenamefont {Georges}}]{schäferTrackingFootprintsSpin2021}%
  \BibitemOpen
  \bibfield  {author} {\bibinfo {author} {\bibfnamefont {T.}~\bibnamefont {Sch{\"a}fer}}, \bibinfo {author} {\bibfnamefont {N.}~\bibnamefont {Wentzell}}, \bibinfo {author} {\bibfnamefont {F.}~\bibnamefont {{\v S}imkovic}}, \bibinfo {author} {\bibfnamefont {Y.-Y.}\ \bibnamefont {He}}, \bibinfo {author} {\bibfnamefont {C.}~\bibnamefont {Hille}}, \bibinfo {author} {\bibfnamefont {M.}~\bibnamefont {Klett}}, \bibinfo {author} {\bibfnamefont {C.~J.}\ \bibnamefont {Eckhardt}}, \bibinfo {author} {\bibfnamefont {B.}~\bibnamefont {Arzhang}}, \bibinfo {author} {\bibfnamefont {V.}~\bibnamefont {Harkov}}, \bibinfo {author} {\bibfnamefont {F.-M.}\ \bibnamefont {Le~R{\'e}gent}}, \bibinfo {author} {\bibfnamefont {A.}~\bibnamefont {Kirsch}}, \bibinfo {author} {\bibfnamefont {Y.}~\bibnamefont {Wang}}, \bibinfo {author} {\bibfnamefont {A.~J.}\ \bibnamefont {Kim}}, \bibinfo {author} {\bibfnamefont {E.}~\bibnamefont {Kozik}}, \bibinfo {author} {\bibfnamefont {E.~A.}\ \bibnamefont {Stepanov}}, \bibinfo {author} {\bibfnamefont
  {A.}~\bibnamefont {Kauch}}, \bibinfo {author} {\bibfnamefont {S.}~\bibnamefont {Andergassen}}, \bibinfo {author} {\bibfnamefont {P.}~\bibnamefont {Hansmann}}, \bibinfo {author} {\bibfnamefont {D.}~\bibnamefont {Rohe}}, \bibinfo {author} {\bibfnamefont {Y.~M.}\ \bibnamefont {Vilk}}, \bibinfo {author} {\bibfnamefont {J.~P.~F.}\ \bibnamefont {LeBlanc}}, \bibinfo {author} {\bibfnamefont {S.}~\bibnamefont {Zhang}}, \bibinfo {author} {\bibfnamefont {A.-M.~S.}\ \bibnamefont {Tremblay}}, \bibinfo {author} {\bibfnamefont {M.}~\bibnamefont {Ferrero}}, \bibinfo {author} {\bibfnamefont {O.}~\bibnamefont {Parcollet}},\ and\ \bibinfo {author} {\bibfnamefont {A.}~\bibnamefont {Georges}},\ }\href {https://doi.org/10.1103/PhysRevX.11.011058} {\bibfield  {journal} {\bibinfo  {journal} {Physical Review X}\ }\textbf {\bibinfo {volume} {11}},\ \bibinfo {pages} {011058} (\bibinfo {year} {2021})}\BibitemShut {NoStop}%
\bibitem [{\citenamefont {Raghu}\ \emph {et~al.}(2010)\citenamefont {Raghu}, \citenamefont {Kivelson},\ and\ \citenamefont {Scalapino}}]{raghuSuperconductivityRepulsiveHubbard2010}%
  \BibitemOpen
  \bibfield  {author} {\bibinfo {author} {\bibfnamefont {S.}~\bibnamefont {Raghu}}, \bibinfo {author} {\bibfnamefont {S.~A.}\ \bibnamefont {Kivelson}},\ and\ \bibinfo {author} {\bibfnamefont {D.~J.}\ \bibnamefont {Scalapino}},\ }\href {https://doi.org/10.1103/PhysRevB.81.224505} {\bibfield  {journal} {\bibinfo  {journal} {Physical Review B}\ }\textbf {\bibinfo {volume} {81}},\ \bibinfo {pages} {224505} (\bibinfo {year} {2010})}\BibitemShut {NoStop}%
\bibitem [{\citenamefont {Bulut}\ and\ \citenamefont {Scalapino}(1992)}]{bulutWeakcouplingModelSpin1992}%
  \BibitemOpen
  \bibfield  {author} {\bibinfo {author} {\bibfnamefont {N.}~\bibnamefont {Bulut}}\ and\ \bibinfo {author} {\bibfnamefont {D.~J.}\ \bibnamefont {Scalapino}},\ }\href {https://doi.org/10.1103/PhysRevB.45.2371} {\bibfield  {journal} {\bibinfo  {journal} {Physical Review B}\ }\textbf {\bibinfo {volume} {45}},\ \bibinfo {pages} {2371} (\bibinfo {year} {1992})}\BibitemShut {NoStop}%
\bibitem [{\citenamefont {Spa{\l}ek}(2007)}]{spalekTJModelThen2007}%
  \BibitemOpen
  \bibfield  {author} {\bibinfo {author} {\bibfnamefont {J.}~\bibnamefont {Spa{\l}ek}},\ }\href {https://doi.org/10.12693/APhysPolA.111.409} {\bibfield  {journal} {\bibinfo  {journal} {Acta Physica Polonica A}\ }\textbf {\bibinfo {volume} {111}},\ \bibinfo {pages} {409} (\bibinfo {year} {2007})}\BibitemShut {NoStop}%
\bibitem [{\citenamefont {Jiang}\ and\ \citenamefont {Devereaux}(2019)}]{jiangSuperconductivityDopedHubbard2019}%
  \BibitemOpen
  \bibfield  {author} {\bibinfo {author} {\bibfnamefont {H.-C.}\ \bibnamefont {Jiang}}\ and\ \bibinfo {author} {\bibfnamefont {T.~P.}\ \bibnamefont {Devereaux}},\ }\href {https://doi.org/10.1126/science.aal5304} {\bibfield  {journal} {\bibinfo  {journal} {Science}\ }\textbf {\bibinfo {volume} {365}},\ \bibinfo {pages} {1424} (\bibinfo {year} {2019})}\BibitemShut {NoStop}%
\bibitem [{\citenamefont {{Simons Collaboration on the Many-Electron Problem}}\ \emph {et~al.}(2020)\citenamefont {{Simons Collaboration on the Many-Electron Problem}}, \citenamefont {Qin}, \citenamefont {Chung}, \citenamefont {Shi}, \citenamefont {Vitali}, \citenamefont {Hubig}, \citenamefont {Schollw{\"o}ck}, \citenamefont {White},\ and\ \citenamefont {Zhang}}]{simonscollaborationonthemany-electronproblemAbsenceSuperconductivityPure2020}%
  \BibitemOpen
  \bibfield  {author} {\bibinfo {author} {\bibnamefont {{Simons Collaboration on the Many-Electron Problem}}}, \bibinfo {author} {\bibfnamefont {M.}~\bibnamefont {Qin}}, \bibinfo {author} {\bibfnamefont {C.-M.}\ \bibnamefont {Chung}}, \bibinfo {author} {\bibfnamefont {H.}~\bibnamefont {Shi}}, \bibinfo {author} {\bibfnamefont {E.}~\bibnamefont {Vitali}}, \bibinfo {author} {\bibfnamefont {C.}~\bibnamefont {Hubig}}, \bibinfo {author} {\bibfnamefont {U.}~\bibnamefont {Schollw{\"o}ck}}, \bibinfo {author} {\bibfnamefont {S.~R.}\ \bibnamefont {White}},\ and\ \bibinfo {author} {\bibfnamefont {S.}~\bibnamefont {Zhang}},\ }\href {https://doi.org/10.1103/PhysRevX.10.031016} {\bibfield  {journal} {\bibinfo  {journal} {Physical Review X}\ }\textbf {\bibinfo {volume} {10}},\ \bibinfo {pages} {031016} (\bibinfo {year} {2020})}\BibitemShut {NoStop}%
\bibitem [{\citenamefont {Huang}\ \emph {et~al.}(2018)\citenamefont {Huang}, \citenamefont {Mendl}, \citenamefont {Jiang}, \citenamefont {Moritz},\ and\ \citenamefont {Devereaux}}]{huangStripeOrderPerspective2018}%
  \BibitemOpen
  \bibfield  {author} {\bibinfo {author} {\bibfnamefont {E.~W.}\ \bibnamefont {Huang}}, \bibinfo {author} {\bibfnamefont {C.~B.}\ \bibnamefont {Mendl}}, \bibinfo {author} {\bibfnamefont {H.-C.}\ \bibnamefont {Jiang}}, \bibinfo {author} {\bibfnamefont {B.}~\bibnamefont {Moritz}},\ and\ \bibinfo {author} {\bibfnamefont {T.~P.}\ \bibnamefont {Devereaux}},\ }\href {https://doi.org/10.1038/s41535-018-0097-0} {\bibfield  {journal} {\bibinfo  {journal} {npj Quantum Materials}\ }\textbf {\bibinfo {volume} {3}},\ \bibinfo {pages} {22} (\bibinfo {year} {2018})}\BibitemShut {NoStop}%
\bibitem [{\citenamefont {{\v S}imkovic}\ \emph {et~al.}(2024)\citenamefont {{\v S}imkovic}, \citenamefont {Rossi}, \citenamefont {Georges},\ and\ \citenamefont {Ferrero}}]{simkovicOriginFatePseudogap2024}%
  \BibitemOpen
  \bibfield  {author} {\bibinfo {author} {\bibfnamefont {F.}~\bibnamefont {{\v S}imkovic}}, \bibinfo {author} {\bibfnamefont {R.}~\bibnamefont {Rossi}}, \bibinfo {author} {\bibfnamefont {A.}~\bibnamefont {Georges}},\ and\ \bibinfo {author} {\bibfnamefont {M.}~\bibnamefont {Ferrero}},\ }\href {https://doi.org/10.1126/science.ade9194} {\bibfield  {journal} {\bibinfo  {journal} {Science}\ }\textbf {\bibinfo {volume} {385}},\ \bibinfo {pages} {eade9194} (\bibinfo {year} {2024})}\BibitemShut {NoStop}%
\bibitem [{\citenamefont {Patel}\ and\ \citenamefont {Changlani}(2022)}]{patelManybodyEnergyInvariant2022}%
  \BibitemOpen
  \bibfield  {author} {\bibinfo {author} {\bibfnamefont {A.~A.}\ \bibnamefont {Patel}}\ and\ \bibinfo {author} {\bibfnamefont {H.~J.}\ \bibnamefont {Changlani}},\ }\href {https://doi.org/10.1103/PhysRevB.105.L201108} {\bibfield  {journal} {\bibinfo  {journal} {Physical Review B}\ }\textbf {\bibinfo {volume} {105}},\ \bibinfo {pages} {L201108} (\bibinfo {year} {2022})}\BibitemShut {NoStop}%
\bibitem [{\citenamefont {Liu}\ \emph {et~al.}(2026)\citenamefont {Liu}, \citenamefont {Kumar}, \citenamefont {Ma}, \citenamefont {Phillips}, \citenamefont {Changlani},\ and\ \citenamefont {Bernevig}}]{liuEnergyresolvedCurrentResponse2026}%
  \BibitemOpen
  \bibfield  {author} {\bibinfo {author} {\bibfnamefont {S.}~\bibnamefont {Liu}}, \bibinfo {author} {\bibfnamefont {A.}~\bibnamefont {Kumar}}, \bibinfo {author} {\bibfnamefont {Y.}~\bibnamefont {Ma}}, \bibinfo {author} {\bibfnamefont {P.~W.}\ \bibnamefont {Phillips}}, \bibinfo {author} {\bibfnamefont {H.~J.}\ \bibnamefont {Changlani}},\ and\ \bibinfo {author} {\bibfnamefont {B.~A.}\ \bibnamefont {Bernevig}},\ }\href {https://doi.org/10.48550/arXiv.2611.10124} {\bibinfo {title} {Energy-resolved current response and the crossover between two approximately linear-in-t resistivity regimes in the infinite-u {{Hubbard}} model}} (\bibinfo {year} {2026}),\ \Eprint {https://arxiv.org/abs/2611.10124} {arXiv:2611.10124} \BibitemShut {NoStop}%
\bibitem [{\citenamefont {Giuliani}\ and\ \citenamefont {Vignale}(2005)}]{giulianiQuantumTheoryElectron2005a}%
  \BibitemOpen
  \bibfield  {author} {\bibinfo {author} {\bibfnamefont {G.}~\bibnamefont {Giuliani}}\ and\ \bibinfo {author} {\bibfnamefont {G.}~\bibnamefont {Vignale}},\ }\href {https://doi.org/10.1017/CBO9780511619915} {\emph {\bibinfo {title} {Quantum {{Theory}} of the {{Electron Liquid}}}}},\ \bibinfo {edition} {1st}\ ed.\ (\bibinfo  {publisher} {Cambridge University Press},\ \bibinfo {year} {2005})\ Chap.~\bibinfo {chapter} {3}\BibitemShut {NoStop}%
\end{thebibliography}%

\appendix
\onecolumngrid \newpage

\section{Operators in the clustered basis}
\label{app:ops}
In this appendix, we give explicit formulas for various operators in the clustered basis, as defined in \secref{subsec:mm}.

\subsection{BCS pairing}
\label{app:bcs}
We provide a short proof of \equref{eq:delta-cluster}, and apply it to $s$- and $d$-wave pairing. Starting from the definition given in the text for the pairing amplitude operator, we apply the clustering transformation given in \equref{eq:cluster} and simplify:
\begin{align}
\hat \Delta^\dag &= \sum_\kk V_{\kk}c_{\kk \uarr}^\dag c_{-\kk \darr}^\dag
\label{eq:delta-folded}
\\[0.2cm]
&= \frac1n {\sum_\mathbf k}V_{\mathbf k} \sum_{\alpha \beta}  c_{\mathbf k \alpha \uarr}^\dag c_{-\mathbf k \beta \darr}^\dag
\\[0.2cm]
&= \frac1n {\sum_\mathbf p}'{\sum_\mathbf q}''V_{\mathbf p + \mathbf q} \sum_{\alpha \beta}  c_{\mathbf p + \mathbf q \alpha \uarr}^\dag c_{-(\mathbf p + \mathbf q) \beta \darr}^\dag
\\[0.2cm]
&= \frac1n {\sum_\mathbf p}'{\sum_\mathbf q}''V_{\mathbf p + \mathbf q} \sum_{\alpha \beta} e^{i\mathbf q \cdot (\mathbf r_\alpha - \mathbf r_\beta)}  c_{\mathbf p \alpha \uarr}^\dag c_{-\mathbf p \beta \darr}^\dag,
\label{eq:delta-uncluster}
\end{align}
where we used the summation formula $\sum_\kk f(\kk) = \sum'_\pp \sum''_\mathbf qf(\pp + \qq)$, and the phase shift property of operators in the clustered basis $c_{\kk +  \qq\alpha \sigma} = e^{-i\qq \cdot \mathbf r_\alpha}c_{\kk\alpha \sigma}$, where $\qq \in \Lambda_c^*$. Now we consider the two relevant pairing symmetries:
\begin{itemize}
    \item The $s$-wave attraction remains local in the clustered basis for any geometry, which can be shown via the orthogonality relation $\frac1n\sum_{\mathbf q}'' e^{i\mathbf q \cdot (\mathbf r_\alpha - \mathbf r_\beta)} = \delta_{\alpha\beta}$ detailed in the supplementary materials of Ref.~\cite{maiTwistingHubbardModel2026}:
    \begin{align}
    \hat \Delta ^\dag &= {\sum_{\mathbf p \alpha}}'  c_{\mathbf p \alpha \uarr}^\dag c_{-\mathbf p \alpha \darr}^\dag.
    \end{align}
    \item The $d$-wave pairing amplitude operator can be written as:
    \begin{align}
    \hat \Delta ^\dag &= \frac1n {\sum_\mathbf p}'{\sum_\mathbf q}''(\cos(p_x + q_x) - \cos(p_y + q_y)) \times \sum_{\alpha \beta} e^{i\mathbf q \cdot (\mathbf r_\alpha - \mathbf r_\beta)}  c_{\mathbf p \alpha \uarr}^\dag c_{-\mathbf p \beta \darr}^\dag.
    \label{eq:d-wave-delta}
    \end{align}
    For the $2\times 2$ cluster of \figref{fig:clusters}, we have $n = 4$ and $\mathbf Q = \{(0, 0), (\pi, 0), (0, \pi), (\pi, \pi)\}$, hence:
    \begin{align}
    \hat \Delta ^\dag &= \frac14{\sum_\mathbf p}'\bigg[(\cos(p_x) - \cos(p_y)) \sum_{\alpha \beta} e^{i(0, 0) \cdot (\mathbf r_\alpha - \mathbf r_\beta)} c_{\mathbf p \alpha \uarr}^\dag c_{-\mathbf p \beta \darr}^\dag -(\cos(p_x) - \cos(p_y)) \sum_{\alpha \beta} e^{i(\pi, \pi) \cdot (\mathbf r_\alpha - \mathbf r_\beta)}c_{\mathbf p \alpha \uarr}^\dag c_{-\mathbf p \beta \darr}^\dag
    \notag
    \\[0.2cm]
    &\qquad\qquad +(\cos(p_x) + \cos(p_y)) \sum_{\alpha \beta} e^{i(0, \pi) \cdot (\mathbf r_\alpha - \mathbf r_\beta)}c_{\mathbf p \alpha \uarr}^\dag c_{-\mathbf p \beta \darr}^\dag  -(\cos(p_x) + \cos(p_y)) \sum_{\alpha \beta} e^{i(\pi, 0) \cdot (\mathbf r_\alpha - \mathbf r_\beta)}c_{\mathbf p \alpha \uarr}^\dag c_{-\mathbf p \beta \darr}^\dag\bigg]
    \end{align}
    If $\mathbf r_\alpha - \mathbf r_\beta$ is not a NN vector, then the corresponding terms cancel (the first cancels with the second and the third with the fourth). Using the notation $\lang \alpha \beta\rang_{x}$ ($\lang \alpha \beta\rang_{y}$) to indicate a sum over NN bonds along the $x$ ($y$) direction: 
    \begin{align}
    \hat \Delta ^\dag &= \frac12{\sum_\mathbf p}'\left[(\cos(p_x) - \cos(p_y)) \sum_{\lang \alpha \beta\rang}  c_{\mathbf p \alpha \uarr}^\dag c_{-\mathbf p \beta \darr}^\dag +(\cos(p_x) + \cos(p_y)) \sum_{\lang \alpha \beta\rang} e^{i(0, \pi) \cdot (\mathbf r_\alpha - \mathbf r_\beta)}c_{\mathbf p \alpha \uarr}^\dag c_{-\mathbf p \beta \darr}^\dag\right]
    \\[0.2cm]
    &= {\sum_{\mathbf p}}' \left[ \cos p_x \sum_{\langle \alpha\beta \rangle_x} c_{\mathbf p \alpha \uarr}^\dag c_{-\mathbf p \beta \darr}^\dag - \cos p_y \sum_{\langle \alpha\beta \rangle_y} c_{\mathbf p \alpha \uarr}^\dag c_{-\mathbf p \beta \darr}^\dag \right]
    \end{align}
    This calculation shows that $d$-wave pairing is clearly encoded in the momentum-mixing scheme, with $\cos p_x$ and $\cos p_y$ being the form factors along the orthogonal directions.
\end{itemize}

\subsection{Hopping matrices}
\label{app:clusters}
Here we explicitly write the hopping matrix $t^{\alpha \beta}(\kk)$ of \equref{eq:twisted-cluster}, as obtained via the usual tight-binding method for a crystal whose unit cell is an $n$-site cluster.

\subsubsection{One dimension}
The hopping matrix for an $n$-site cluster on the one-dimensional chain with NN hopping $t$ and lattice parameter $a = 1$ is given by:
\begin{align}
t^{\alpha \beta}(k)  &= -t(e^{ik}\delta_{\alpha+1, \beta} + e^{-ik}\delta_{\alpha - 1, \beta}),
\end{align}
where the Kronecker deltas are periodic modulo the cluster size, meaning $\delta_{0, n} = 1$. For $n = 1$, this reduces to the usual formula $-2 t \cos k$.

\subsubsection{Two dimensions}
The hopping matrices for the square lattice with nearest-neighbor hopping $t$, next-nearest-neighbor hopping $t'$, and lattice parameter $a=1$ with the clusters of \figref{fig:clusters} are given by~\cite{maiTwistingHubbardModel2026}:
\begin{align}
\notag\\[-0.4cm]
&\text{For } n = 1: &\qquad  t(\kk) &= \varepsilon_x(\kk) + \varepsilon_y(\kk) + \varepsilon'(\kk),
\\[0.6cm]
&\text{For } n = 2: &\qquad  t^{\alpha \beta}(\kk) &= \begin{pmatrix}
\varepsilon'(\kk) & \varepsilon_x(\kk) + \varepsilon_y(\kk)
\\[0.2cm]
\varepsilon_x(\kk) + \varepsilon_y(\kk) & \varepsilon'(\kk)
\end{pmatrix},
\label{eq:hopping-n2}
\\[0.6cm]
&\text{For } n = 4: &\qquad  t^{\alpha \beta}(\kk) &= \begin{pmatrix}
0 & \varepsilon_x(\kk) & \varepsilon_y(\kk) & \varepsilon'(\kk)
\\[0.2cm]
\varepsilon_x(\kk) & 0 & \varepsilon'(\kk) & \varepsilon_y(\kk)
\\[0.2cm]
\varepsilon_y(\kk) & \varepsilon'(\kk) & 0 & \varepsilon_x(\kk)
\\[0.2cm]
\varepsilon'(\kk) & \varepsilon_y(\kk) & \varepsilon_x(\kk) & 0
\end{pmatrix},
\label{eq:hopping-n4}
\end{align}
where we used the shorthand $\varepsilon_x(\kk) = -2t \cos k_x$, $\varepsilon_y(\kk) = -2t \cos k_y$ and $\varepsilon'(\kk) = -4 t' \cos k_x \cos k_y$. The $n = 2$ matrix is written in the basis $\{(0, 0); (1, 0)\}$ and the $n = 4$ matrix in the basis $\{(0, 0); (1, 0); (0, 1); (1, 1)\}$.

\subsection{Spectral function}
\label{app:spectral}
The spectral function is obtained from the imaginary part of the retarded Green's function, and can be written as a sum over $\text{FBZ}_0$, or over the rBZ via the clustering change of basis \equref{eq:cluster}:
\begin{align}
A(\omega) &= \frac1N\sum_{\kk \sigma}\sum_{\nu \mu} (P_\nu + P_\mu)|\lang \nu  \mid c_{\kk \sigma} \mid \mu \rang|^2 \delta(\omega - (E_\mu - E_\nu))
\\[0.2cm]
&= \frac1N{\sum_{\kk \sigma}}'\ \frac1n{\sum_\qq}''\sum_{\nu\mu} (P_\nu + P_\mu )|\lang \nu \mid \sum_\alpha  e^{-i \qq \cdot \rr_\alpha} c_{\kk \alpha \sigma} \mid \mu  \rang|^2 \delta(\omega - (E_\mu - E_\nu)),
\end{align}
where $P_\nu = e^{-\beta E_\nu}/Z$ is the thermal population of an eigenstate $\ket \nu$ with energy $E_\nu$ at inverse temperature $\beta = 1/T$, in units where $\hbar = k_B = 1$, with $Z$ being the partition function.

\clearpage

\section{Static Spin Susceptibility in the MMHK model}
\label{app:spin}
In this appendix, we introduce the static spin susceptibility starting from the spin-spin correlation function, and describe its behavior for the MMHK model on the half-filled square lattice for $n = 1, 2, 4$. The spin-spin correlation function is given by:
\begin{align}
\chi_s(\qq, t) &= \frac{i}{N} \theta(t) \lang [S^z(\qq, t), S^z(-\qq, 0)]\rang,
\end{align}
where $\qq$ is the spatial wave vector for the magnetic perturbation, $S^z(\qq) = \frac12{\sum_{\kk}}(c_{\kk \uarr}^\dag c_{\kk + \qq \uarr} - c_{\kk \darr}^\dag c_{\kk + \qq \darr})$ is the spin along $z$ operator for modulations with wave vector $\qq$, and $\theta$ is the Heaviside theta function. This correlation function can be written in frequency space using the Lehmann representation~\cite{bruusManyBodyQuantum2004}:
\begin{align}
\chi_s(\mathbf q, \omega) &= \frac1{N}\sum_{\nu\mu} \frac{P_\mu -  P_\nu}{\omega + i\eta + (E_\nu - E_\mu) } |\lang \nu \mid S^z(\mathbf q)\mid \mu \rang|^2
\end{align}
where $P_\nu = e^{-\beta E_\nu}/Z$ is the thermal population of an eigenstate $\ket \nu$ with energy $E_\nu$ at inverse temperature $\beta = 1/T$, with $Z$ being the partition function, in units where $\hbar = k_B = 1$, and $\eta \to 0^+$ is an infinitesimal broadening. In the context of linear response theory, the Kubo formula connects the spin-spin correlation function to the system's response in $\lang S^z(\qq, t)\rang$, when a perturbation proportional to $ S^z(\qq, t)$ is applied~\cite{bruusManyBodyQuantum2004}, such as a weak magnetic field with wave vector $\mathbf q$.

The Kubo formula is derived under the assumption of unitary evolution, which means that this correlation function is only the correct linear response susceptibility if the system evolves adiabatically~\cite{giulianiQuantumTheoryElectron2005a}. Therefore, we call the static ($\omega \to 0$) limit of this correlation function the ``static \emph{adiabatic} response'':
\begin{align}
\chi_s^\text{adi}(\qq) &= \lim_{\omega \to 0} \frac1{N}\sum_{\nu\mu} \frac{P_\mu -  P_\nu}{\omega + i\eta + (E_\nu - E_\mu)}|\lang \nu \mid S^z(\mathbf q)\mid \mu \rang|^2.
\end{align}

The Kubo response $\chi_s(\mathbf q, \omega)$ is observed only if the system is kept thermally isolated for many periods of the perturbation, which becomes impractical as $\omega \to 0$. If instead the system is held at a fixed temperature $T$ via coupling to a heat bath, the linear response of the system in the observable $S^z(\qq)$, when subjected to a constant perturbation of the form $-f \cdot S^z(-\qq) = -f[S^z(\qq)]^\dag$, is defined as:
\begin{align}
\chi_s^\text{iso}(\qq) &= \frac1{N}\lim_{f \to 0}\frac{\text{Tr}\{S^z(\qq) \rho_f\} - \text{Tr}\{S^z(\qq) \rho_0\}}{f},
\end{align}
where $f$ is the strength of the perturbation, $\rho_f$ is the thermal state for the perturbed Hamiltonian, and $\rho_0$ is the thermal state for the unperturbed Hamiltonian. This quantity is called the ``static isothermal response'', and it was computed in Ref.~\cite{giulianiQuantumTheoryElectron2005a}, where it is found that
\begin{align}
\chi_s^\text{iso}(\qq) &= \chi_s^\text{adi}(\qq) + \frac{\beta}{N}\left(\sum_{\nu =^E \mu}P_\nu|\lang \nu \mid S^z(\mathbf q)\mid \mu \rang|^2  - \text{Tr}\{ S^z(\qq)\rho_0\}^2\right),
\end{align}
where $\nu =^E \mu$ indicates the sum is over eigenstates with the same energy. For the MMHK model, the spin symmetry of the unperturbed Hamiltonian implies that ${\text{Tr}\{ S^z(\qq)\rho_0\} = 0}$, therefore:
\begin{align}
\chi_s^\text{iso}(\qq) &= \frac1{N}\sum_{\nu\ne^E\mu} \frac{P_\mu -  P_\nu}{E_\nu - E_\mu}|\lang \nu \mid S^z(\mathbf q)\mid \mu \rang|^2 + \frac{\beta}{N}\sum_{\nu =^E \mu}P_\nu|\lang \nu \mid S^z(\mathbf q)\mid \mu \rang|^2.
\label{eq:chi-solver}
\end{align}

The correct zero-temperature susceptibility in the thermodynamic limit is obtained by first taking $N \to +\infty$ and only then $\beta \to +\infty$. The opposite order of limits can lead to a diverging susceptibility for finite $N$ which does not appear in the infinite system (via the $\beta$-proportional term). Therefore, in our numerical calculations we introduce a minimum temperature used to compute the spin susceptibility, $T_\text{min}$, dependent on system size. This avoids spurious divergences due to finite-size effects.

Our solver computes $\chi_s^\text{iso}(\qq)$ via \equref{eq:chi-solver}, using the eigenstates $\ket \nu$ obtained from SCED at temperature $T$, using ${\beta = 1/\max\{T, T_\text{min}\}}$. In \secref{subsec:Tf-SC} of the main text, when working with the 2D square lattice with ${t = 1}$, we use $T_\text{min} = 1/(2L)$ where $L$ is the linear dimension of the lattice, e.g. $N = L^2$. The $1/L$ factor is the energy discretization for a finite-size lattice, while the factor of $1/2$ was found through testing with various interaction strengths, mixing momenta, and superconducting couplings.
Finally, we remark that computing $\chi_s^\text{iso}(\qq)$ is possible under the no-communication constraint explained in \secref{sec:methods} as long as $\qq \in \QQ$. From the phase shift property $c_{\kk +  \pp\alpha \sigma} = e^{-i\pp \cdot \rr_\alpha}c_{\kk\alpha \sigma}$ for $\pp \in \Lambda_c^*$, we conclude that the folded versions of $c_{\kk +\qq\alpha \sigma}$ act on $\kk$ as long as $\qq \in \Lambda_c^*$, which is satisfied if $\qq \in \QQ$.

\subsection{$n = 1$: Analytical solution}
\label{appsub:n1}
Here we evaluate \equref{eq:chi-solver} analytically, showing that the FM divergence is caused by the existence of macroscopic number of singly-occupied states, while the AFM susceptibility is suppressed by the HK interaction. We also note that for $n=1$ our solver cannot directly implement \equref{eq:chi-solver} because the AFM wave vector is not in the set of mixing momenta, making the AFM formula especially useful.

First, we introduce the following quantities in the HK model, given by \equref{eq:mmhk} with $n = 1$~\cite{hatsugaiExactlySolvableModel1992}: $\varepsilon_\kk$ is the kinetic energy at momentum $\mathbf k$, $\xi_\kk = \varepsilon_\kk - \mu$ is the dispersion relation, $z_\kk = e^{-\beta \xi_\kk}$ is its Boltzmann weight, and $Z_\mathbf k = 1 + 2z_\kk + z_\kk^2 e^{-\beta U}$ is the partition function at momentum $\kk$. Now we compute the susceptibility:
\begin{itemize}
    \item For $\mathbf q = \mathbf 0$, \equref{eq:chi-solver} simplifies because $S^z(\mathbf 0)$ contains only number operators, hence only the diagonal terms contribute to the susceptibility, leading to:
    \begin{align}
    \chi_s^\text{iso}(\mathbf 0) &= \frac{\beta}{2N}{\sum_{\kk}}' \frac{z_\mathbf k}{Z_\mathbf k}.
    \end{align}
    For $U = 0$, this reduces to the Pauli susceptibility of a non-interacting electron gas. For $U > 0$, we rewrite it using the singly-occupied $\kk$-point density $n_\text{single} = \sum_{\kk\sigma}'\lang n_{\kk \sigma}(1 - n_{\kk\bar \sigma})\rang / N$ as:
    \begin{align}
    \chi_s^\text{iso}(\mathbf 0) &= \frac{\beta}{4} \cdot n_\text{single}.
    \end{align}

    \item For $\mathbf q \ne \mathbf 0$, $S^z(\mathbf q)$ destroys a particle at $\mathbf k + \mathbf q$ and creates one at $\mathbf k$, hence it will have matrix elements between eigenstates where $E_\nu - E_\mu = \varepsilon_\mathbf k - \varepsilon_{\mathbf k + \mathbf q} + mU$, with $m \in \{0, -1, +1\}$ indicating a change in the number of doubly-occupied momenta. Each of these possibilities corresponds to one of the poles in the formula for the adiabatic susceptibility:
    \begin{align}
    \chi_s(\qq, \omega) &= \frac{1}{2N}{\sum_\kk}' \frac{1}{Z_\kk Z_{\kk + \qq}} \Bigg[ \frac{(z_{\kk + \qq} - z_\kk)(1 + z_\kk z_{\kk + \qq} e^{-\beta U})}{\omega + i \eta - (\varepsilon_{\kk + \qq} - \varepsilon_\kk)} + \frac{z_\kk (z_{\kk + \qq} - z_\kk e^{-\beta U})}{\omega + i \eta - (\varepsilon_{\kk + \qq} - \varepsilon_\kk - U)} + \frac{z_{\kk + \qq} (z_{\kk + \qq} e^{-\beta U} - z_\kk)}{\omega + i \eta - (\varepsilon_{\kk + \qq} - \varepsilon_\kk + U)} \Bigg].
    \label{eq:chi-s-n1}
    \end{align}

    The isothermal susceptibility is then obtained by taking the $\omega \to 0$ limit of this formula, as for a general $\qq \ne \mathbf 0$ the $\beta$-divergent term vanishes in the thermodynamic limit: $\chi_s^\text{iso}(\qq) = \lim_{\omega \to 0}\chi_s(\qq, \omega)$.
\end{itemize}

\begin{figure}[t]
    \centering
    \begin{minipage}[b]{0.48\textwidth}
        \centering
        \includegraphics[width=\textwidth]{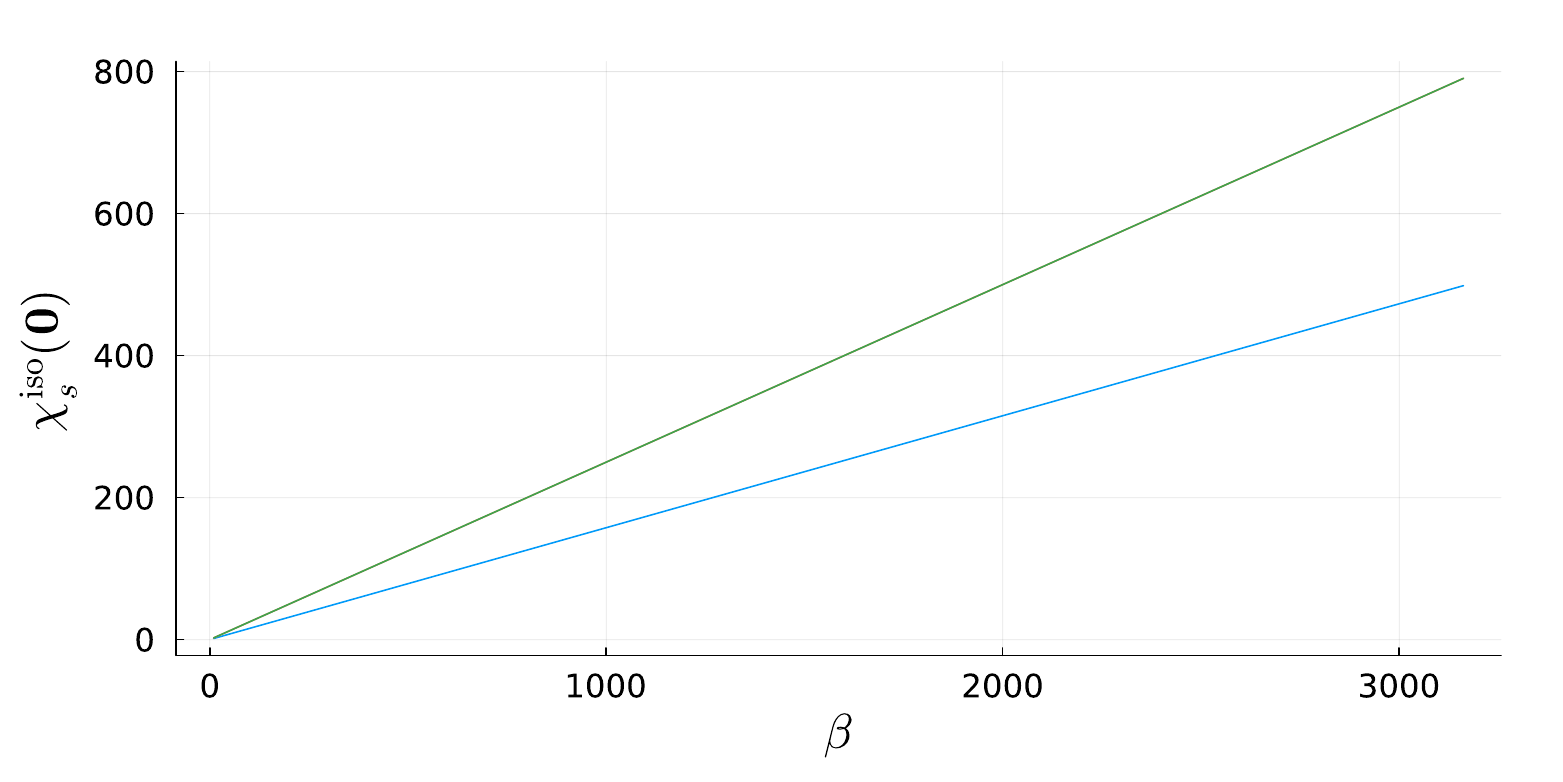}
    \end{minipage}
    \hfill
    \begin{minipage}[b]{0.48\textwidth}
        \centering
        \includegraphics[width=\textwidth]{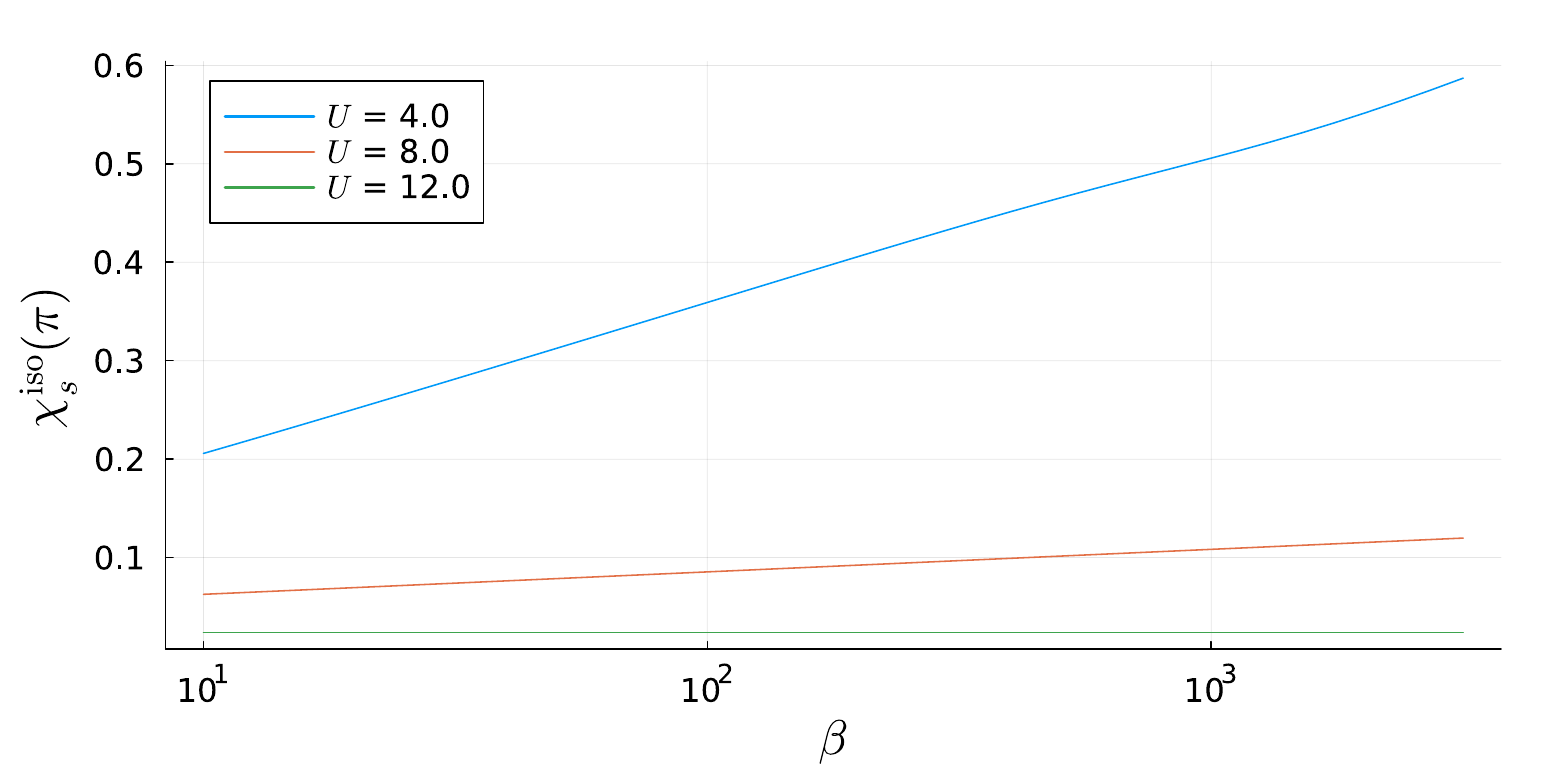}
    \end{minipage}
    \caption{Spin susceptibility for the half-filled HK model on a square lattice with only NN hopping ${t = 1}$, as a function of the inverse temperature $\beta = 1/T$. Left: FM susceptibility, with the lines for $U = 8$ and $U = 12$ overlapping. Right: AFM susceptibility, where larger $U$ suppresses the AFM response (note the $x$-axis has a logarithmic scale).\\
    \params{Calculations were performed with $L = 2048$ and the temperature range was chosen to avoid finite-size effects}.}
    \label{fig:spin-sus-n1}
\end{figure}

In \figref{fig:spin-sus-n1}, we show the FM and AFM susceptibilities of the half-filled HK model on a square lattice. The FM response diverges linearly with $\beta$, while the AFM response diverges logarithmically for $U \le W$, and is finite for $U > W$, where $W = 8$ is the bandwidth of the non-interacting band. This means that the Mott insulating phase polarizes ferromagnetically under an arbitrarily weak uniform field, with only a finite response to an antiferromagnetic perturbation.

This behavior is caused by the appearance of three distinct regions within the Brillouin zone, whose states are either empty ($\lang n_{\kk \sigma}\rang = 0$), singly-occupied ($\lang n_{\kk \sigma}\rang = 1/2$), or doubly-occupied ($\lang n_{\kk \sigma}\rang = 1$)~\cite{hatsugaiExactlySolvableModel1992, heinrichFermionCondensationGeneralized2026a}. The strongly divergent FM response is caused by the singly-occupied region, as these states can be polarized by an arbitrarily small field.

The decreased AFM response, which for a half-filled non-interacting square lattice diverges with $\log^2 \beta$, is caused by the destruction of the original nested Fermi surface. For $U \le W$, the non-interacting Fermi surface is replaced by two jumps in $\lang n_{\kk \sigma}\rang$, delineating two ``quasiparticle Fermi surfaces''. These follow the zeros of the holon and doublon dispersions $\xi_\mathbf k^{(h)} = \varepsilon_\mathbf k - \mu$ and $\xi_\mathbf k^{(d)} = \varepsilon_\mathbf k - \mu + U$ respectively~\cite{phillipsExactTheorySuperconductivity2020}. At half filling, meaning ${\mu = U/2}$, holons (doublons) have zero energy at momenta where $\varepsilon_\mathbf k = +U/2$ ($\varepsilon_\mathbf k = -U/2$). Finally, we note that the non-interacting band structure has the property $\varepsilon_{\mathbf k + \boldsymbol \pi}  = -\varepsilon_{\mathbf k}$, where $\boldsymbol \pi = (\pi, \pi)$, meaning there is still nesting, but it now occurs between the holon and doublon ``quasiparticle Fermi surfaces''. For $0 < U \le W$, this nesting is not at the van Hove singularity, hence the AFM response is reduced compared to the non-interacting case. For $W < U$, there are only singly-occupied \kktext{-points} at $T = 0$, and the AFM response converges to a constant as temperature is decreased. More formally, \equref{eq:chi-s-n1} can be written as follows in the $\omega \to 0$ limit and at half filling:
\begin{align}
\chi_s^\text{iso}(\boldsymbol \pi) &= \frac{1}{4}\int_{0}^{4} d\varepsilon\  \frac{\rho(\varepsilon)}{\left(\cosh(\beta \varepsilon) + e^{\beta U/2}\right)^2} \Bigg[\frac{2e^{\beta U /2}\sinh(\beta \varepsilon)}{\varepsilon} + \frac{e^{\beta U} - e^{-2\beta \varepsilon}}{2\varepsilon + U} - \frac{e^{\beta U} - e^{2\beta \varepsilon}}{2\varepsilon - U} \Bigg]
\end{align}
where we used $\varepsilon_{\mathbf k + \boldsymbol \pi}  = -\varepsilon_{\mathbf k}$, and changed the sum over momenta to an integral over the energy by introducing the non-interacting density of states for the square lattice $\rho(\varepsilon)$. The first two terms in the parenthesis remain finite as $\beta \to +\infty$ for $U > 0$, with the last term being responsible for the $\log \beta$ response, diverging for $\varepsilon = U/2$, which is only in the domain of integration if $U \le W$. For $U = 0$, the last term gives the usual $\log^2\beta$ divergence.

These results motivate momentum mixing as a way to include canonical Hubbard physics, as its AFM spin susceptibility diverges at low temperatures, with the FM response remaining finite~\cite{schäferTrackingFootprintsSpin2021}.

\subsection{$n > 1$: Effective Heisenberg model}
\label{appsub:n2}
\begin{figure}[t]
    \centering
    \setlength{\abovecaptionskip}{0pt}
    % Top row
    \begin{minipage}[b]{0.48\textwidth}
        \centering
        \includegraphics[width=\textwidth]{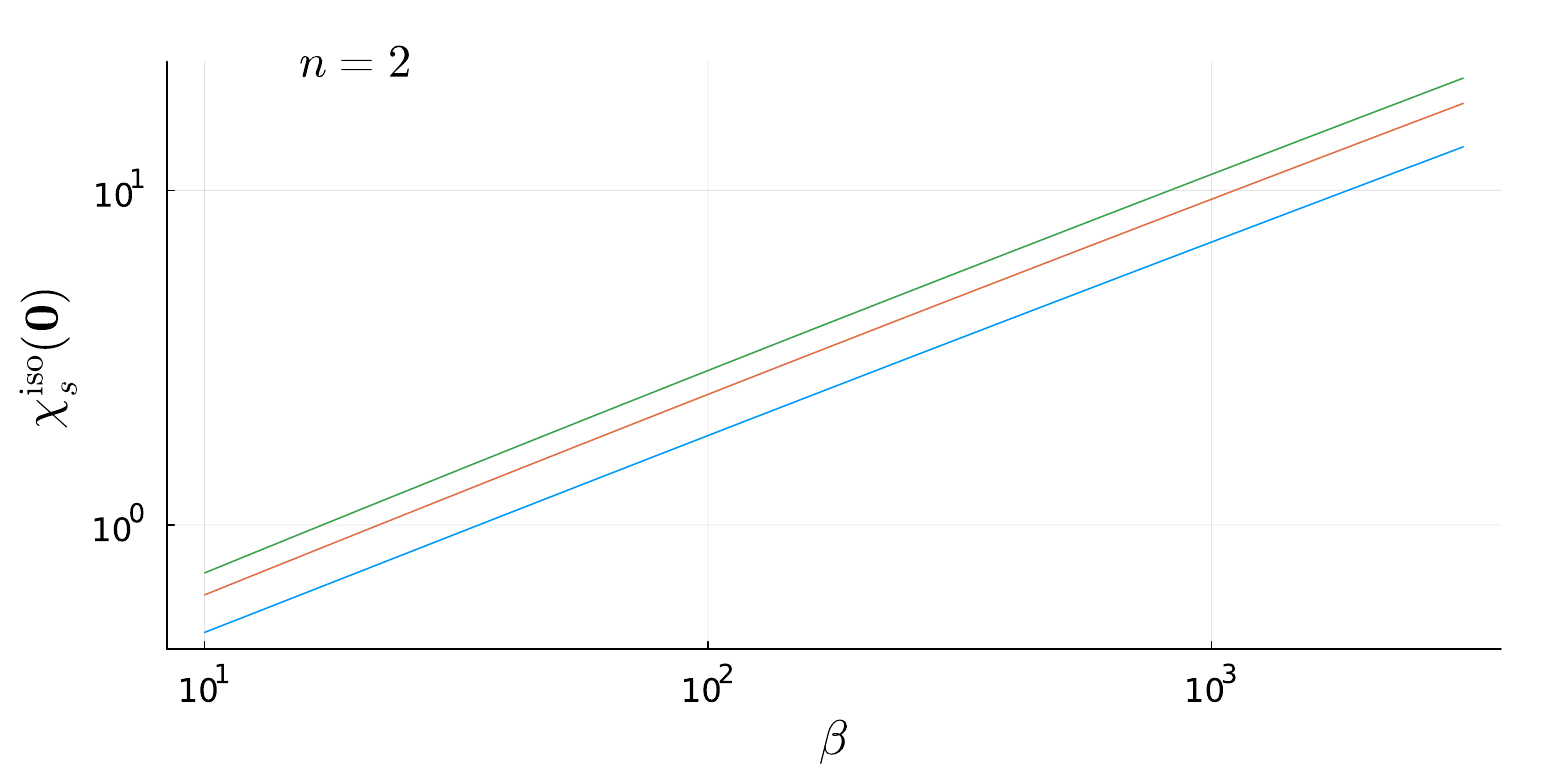}
    \end{minipage}
    \hfill
    \begin{minipage}[b]{0.48\textwidth}
        \centering
        \includegraphics[width=\textwidth]{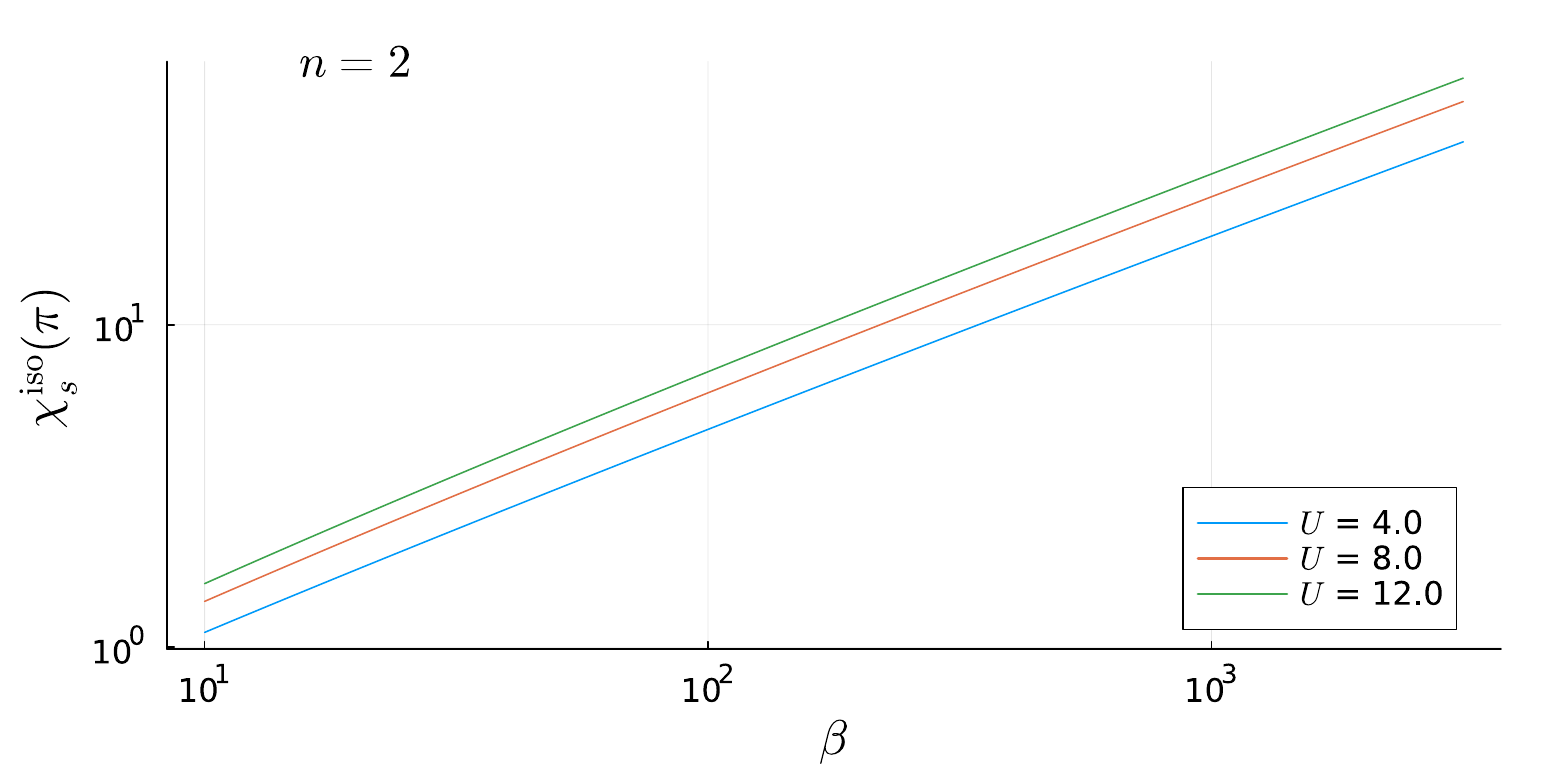}
    \end{minipage}

    \vspace{1em} % Vertical spacing between rows

    % Bottom row
    \begin{minipage}[b]{0.48\textwidth}
        \centering
        \includegraphics[width=\textwidth]{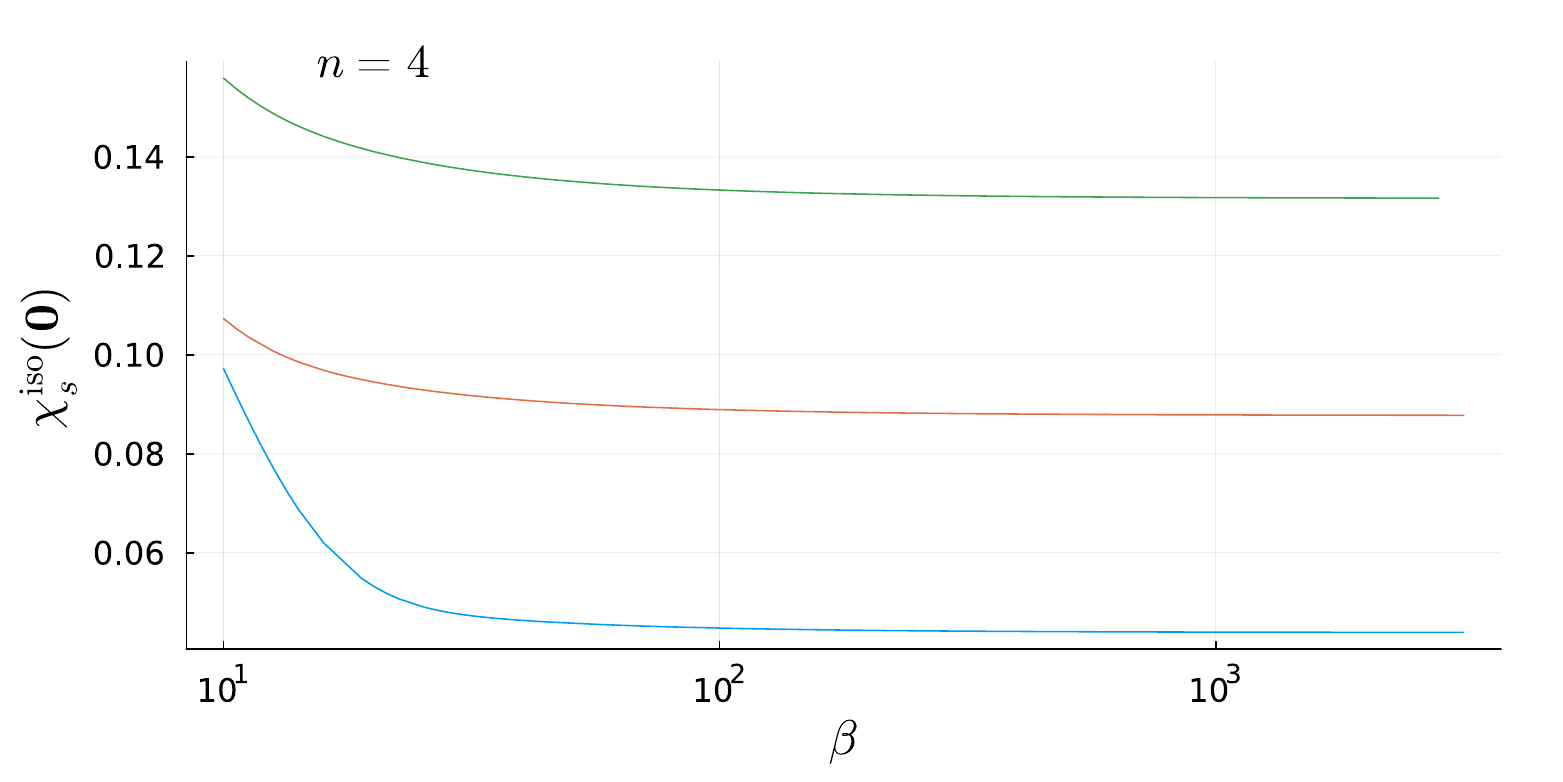}
    \end{minipage}
    \hfill
    \begin{minipage}[b]{0.48\textwidth}
        \centering
        \includegraphics[width=\textwidth]{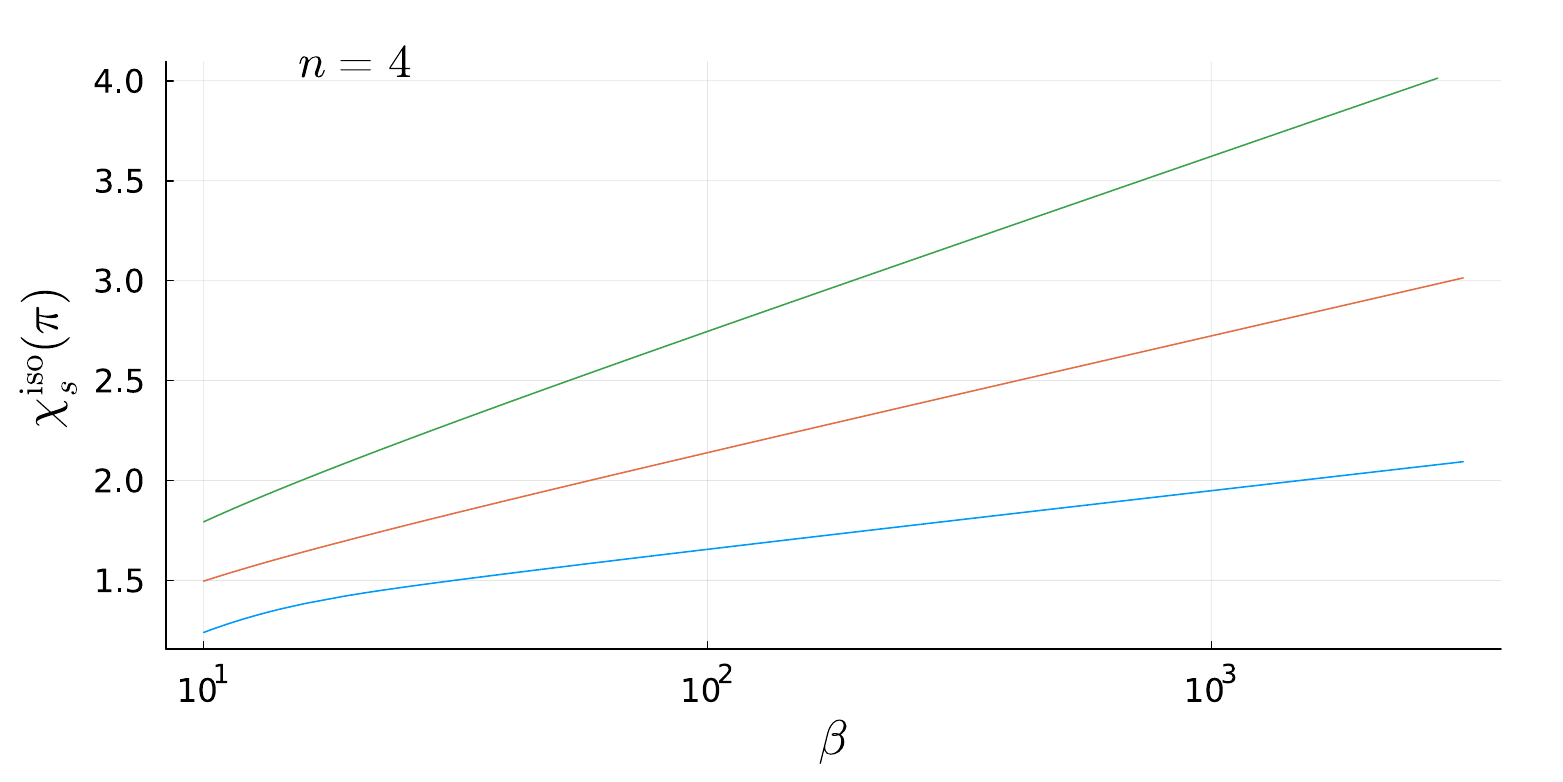}
    \end{minipage}

    \caption{Spin susceptibility for the half-filled MMHK model on a square lattice with only NN hopping ${t = 1}$, as a function of the inverse temperature $\beta = 1/T$. Top row: FM and AFM susceptibilities for $n=2$, in a log-log plot. Bottom row: FM and AFM susceptibilities for $n=4$, with only the $x$-axis having a logarithmic scale.\\
    \params{Calculations were performed with $L = 2048$ and the temperature range was chosen to avoid finite-size effects}.}
    \label{fig:spin-sus-n2}
\end{figure}

The $S^z(\mathbf q)$ operator can be written as follows, via the clustering change of basis \equref{eq:cluster}:
\begin{align}
S^z(\qq) &= \frac1{2}{\sum_{\kk \alpha}}'(c_{\kk\alpha\uarr}^\dag c_{\kk + \qq \alpha\uarr} - c_{\kk\alpha\darr}^\dag c_{\kk + \qq  \alpha\darr}).
\end{align}
In two dimensions, if the cluster includes $\boldsymbol \pi = (\pi, \pi)$ in the mixing momenta and the lattice is bipartite with sublattices $A$ and $B$, as for the clusters of \figref{fig:clusters}, we can write:
\begin{align}
S^z(\boldsymbol \pi) &= \frac1{2}{\sum_{\kk}}'\left(\sum_{\alpha \in A}(\hat n_{\kk\alpha\uarr} - \hat n_{\kk\alpha\darr}) - \sum_{\alpha \in B}(\hat n_{\kk\alpha\uarr}- \hat n_{\kk\alpha\darr})\right).
\label{eq:sz-pi}
\end{align}
Our solver implements the AFM susceptibility by inserting \equref{eq:sz-pi} into \equref{eq:chi-solver}. In \figref{fig:spin-sus-n2}, we show the results of this calculation for the half-filled MMHK model on a square lattice. Stronger local repulsion $U$ enhances both the FM and AFM responses, while maintaining the same qualitative behavior described in \secref{sec:spin-sus} of the main text.

This behavior is explained by noticing that in the large-$U$ limit we obtain an effective Heisenberg model in momentum space, by analogy with the real-space Hubbard model~\cite{spalekTJModelThen2007}. This effective low-energy Hamiltonian arises for momenta where $t^{\alpha \beta}(\kk) \ll U$, as this condition forces each orbital to be strictly singly-occupied. Then, we expect a small FM and a large AFM response for most momenta, but as the exchange coupling is given by $J_{\alpha \beta}(\kk) = 4|t^{\alpha \beta}(\mathbf k)|^2 / U$, momenta with exactly zero hopping will contribute equally to both FM and AFM responses, as in this case all sites are decoupled. More quantitatively, momenta with $\beta J (\kk) \lesssim 1$ contribute $O(\beta)$ to both susceptibilities, decaying exponentially as $e^{-\beta J (\kk)}$ in the FM case and algebraically as $1/J(\kk)$ in the AFM case, as $J(\kk)$ increases.

Applying this idea to the clusters used in \secref{sec:results}, with $t' = 0$, explains the behavior observed in \secref{sec:spin-sus}. For $n = 2$, hopping vanishes along the edge of the rBZ, where $|k_x| + |k_y| = \pi$. Setting $\delta k$ as the distance from these nodal points, the exchange coupling grows as $J(\delta k) \approx J_0 (\delta k)^2$ where $J_0$ is the superexchange energy scale, hence $\beta J (\kk) \lesssim 1 \hArr \delta k \le \beta^{-1/2}$. As there is only one direction away from the edge of the rBZ, the number of points with $O(\beta)$ contributions scales as $1/\sqrt \beta$, leading to a divergence proportional to $\sqrt \beta$, up to logarithmic corrections. For $n = 4$, the hopping matrix is zero only at the corners of the rBZ, where $k_x, k_y = \pm \pi/2$. Now momenta with $\beta J(\kk) \lesssim 1$ occupy an area of order $1/\beta$, as there are two independent directions available to move away from each point, so the FM susceptibility stays finite. The AFM response diverges due to the $1/J(\kk)$ decay: the momentum integral $\int d^2\kk /\lvert\delta\kk\rvert^2$, cut off at $(\delta k)^2 \sim 1/\beta$, gives a logarithmic divergence $\chi_s^\text{iso}(\boldsymbol\pi) \propto \ln\beta$.

In the next two subsections we formalize this reasoning, explicitly computing the low-energy Hamiltonian for $n = 2$ and using it to compute the spin susceptibility for the FM and AFM wave vectors, obtaining their leading-order divergences. Then we identify the scaling behavior of the spin susceptibility and generalize it to explain the observed behavior for $n = 4$.

\subsection{$n = 2$: Low-temperature asymptotics}
\label{appsub:n2-2}
Now we perform the explicit computation for the $n = 2$ case. At half filling, the relevant states have two electrons in each cluster. Using the occupation number basis $\ket{n_{\mathbf k 1\uarr}, n_{\mathbf k 1\darr}, n_{\mathbf k 2\uarr}, n_{\mathbf k 2\darr}}$ for each momentum, these states are $\ket{1010}$ with spin $S_\kk^z = +1$, $\ket{0101}$ with spin $S_\kk^z = -1$, and $\ket{0110}, \ket{1001}, \ket{1100}, \ket{0011}$ with spin $S_\kk^z = 0$. The Hamiltonian for this last subspace, in this basis, is given by (using the notation of \equref{eq:hopping-n2} with $t' = 0$, and omitting the chemical potential shift, which is the same for every state):
\begin{align}
H_\mathbf k &= \begin{pmatrix}
0 & 0 & -\varepsilon_{x}(\kk) - \varepsilon_{y}(\kk) & -\varepsilon_{x}(\kk) - \varepsilon_{y}(\kk)
\\[0.1cm]
0 & 0 & \varepsilon_{x}(\kk) + \varepsilon_{y}(\kk) & \varepsilon_{x}(\kk) + \varepsilon_{y}(\kk)
\\[0.1cm]
-\varepsilon_{x}(\kk) - \varepsilon_{y}(\kk) & \varepsilon_{x}(\kk) + \varepsilon_{y}(\kk) & U & 0
\\[0.1cm]
-\varepsilon_{x}(\kk) - \varepsilon_{y}(\kk) & \varepsilon_{x}(\kk) + \varepsilon_{y}(\kk) & 0 & U
\\[0.1cm]
\end{pmatrix}.
\end{align}

We perform a Schrieffer–Wolff transformation, valid for $U \gg t$, and obtain the following effective Hamiltonian for the low-energy states $\ket{0110}$ and $\ket{1001}$, following a calculation analogous to the real-space Hubbard model~\cite{spalekTJModelThen2007}:
\begin{align}
H_\text{eff} &= \frac{2[\varepsilon_{x}(\kk) + \varepsilon_{y}(\kk)]^2}{U}\begin{pmatrix}
-1 & 1
\\
1 & -1
\end{pmatrix}.
\end{align}

Therefore, the eigenstates and eigenenergies of the effective low-energy Hamiltonian are:
\begin{align}
S^z_\mathbf k = +1:\qquad &\begin{aligned}\ket{+1} &=\ket{1010} &\qquad H_\text{eff}  \ket{+1} &= 0 \ket{+1}\end{aligned}
\\[0.1cm]
S^z_\mathbf k = -1:\qquad &\begin{aligned}\ket{-1} &=\ket{0101} &\qquad H_\text{eff}  \ket{-1} &= 0 \ket{-1}\end{aligned}
\\[0.2cm]
S_\mathbf k^z = 0: \qquad &\begin{aligned}
\ket{+} &= \frac1{\sqrt 2}(\ket{0110} + \ket{1001}) &\qquad H_\text{eff}  \ket{+} &= 0\ket +
\\[0.1cm]
\ket{-} &= \frac1{\sqrt 2}(\ket{0110} - \ket{1001}) &\qquad H_\text{eff}  \ket{-} &= -J(\kk)\ket -
\end{aligned}
\end{align}
where $J(\kk) = 4[\varepsilon_{x}(\mathbf k) + \varepsilon_{y}(\mathbf k)]^2 / U$ is the exchange coupling.

Now we compute the FM and AFM susceptibilities starting from \equref{eq:chi-solver}. For the FM case only the diagonal matrix elements of $S^z(\mathbf 0)$ are non-zero, hence only the $\beta$-proportional term contributes:
\begin{align}
\chi_s^\text{iso}(\mathbf 0) &= \frac{\beta}{N}{\sum_{\mathbf k}}' (P_{+1}|\lang +1 \mid S_\kk^z(\mathbf 0)\mid +1 \rang|^2 + P_{-1}|\lang -1 \mid S_\kk^z(\mathbf 0)\mid -1 \rang|^2) = \frac{2\beta}{N}{\sum_{\mathbf k}}'\frac{1}{3 + e^{\beta J(\mathbf k)}}
\end{align}
At this point we notice that only momenta with $\beta J(\kk) \lesssim 1$ will contribute to the sum, which happens when $\kk$ sits near the edge of the rBZ. We change the summation into an integral over the rBZ, and use the system's $C_4$ symmetry to reduce the integration region to $k_x, k_y > 0$, obtaining:
\begin{align}
\chi_s^\text{iso}(\mathbf 0) &= \frac{2\beta}{\pi^2}\int_0^{\pi}dk_x\int_0^{\pi-k_x} dk_y\ \frac{1}{3 + e^{\beta J(\mathbf k)}}.
\end{align}
Expanding the definition of $J(\kk)$, changing to variables $u = \pi/2 - (k_x - k_y)/2$ and $v = \pi/2 - (k_x + k_y)/2$, and defining the constants $J_0 = 4t^2/ U$ and $A = 4\sqrt{\beta J_0}$:
\begin{align}
\chi_s^\text{iso}(\mathbf 0) &= \frac{8\beta}{\pi^2}\int_{0}^{\pi/2} du \int_{0}^{u}dv\ \frac{1}{3 + e^{A^2\sin^2 u\sin^2 v}}.
\end{align}
Now we change to the variable $x = A \sin u \sin v$ and approximate $dx = A \sin u\ dv$, since the integrand is exponentially suppressed once $A\sin u\sin v \gg 1$, meaning only $v \lesssim 1/(A\sin u)$ contributes at large $A$:
\begin{align}
\chi_s^\text{iso}(\mathbf 0) &\approx \frac{8\beta}{A\pi^2}\int_{0}^{\pi/2} \frac{du}{\sin u} \int_{0}^{A\sin^2u}dx\ \frac{1}{3 + e^{x^2}}
\\[0.2cm]
&= \frac{8\beta}{A\pi^2}\int_{0}^{A}dx\  \frac{1}{3 + e^{x^2}}\int_{\arcsin\sqrt{x/A}}^{\pi/2}\frac{du}{\sin u}
\\[0.2cm]
&= -\frac{8\beta}{A\pi^2}\int_{0}^{A}dx\  \frac{1}{3 + e^{x^2}}\ln \left(\tan\left(\frac12 \arcsin\sqrt{x/A}\right)\right)
\\[0.2cm]
&\approx \frac{8\beta}{A\pi^2}\int_{0}^{A}dx\  \frac{1}{3 + e^{x^2}}\left[\ln(2) - \ln \sqrt{x / A}\right],
\end{align}
where in the last step we expanded the argument of the tangent to first order in $\sqrt{x/A}$. In the limit $\beta \to +\infty$, the domain of integration extends to infinity, hence we obtain:
\begin{align}
\chi_s^\text{iso}(\mathbf 0) &\approx \frac{C_0}{2\pi^2}\sqrt\frac{\beta}{J_0}  \cdot \ln(\beta J_0) + \frac{4\ln 2 \cdot C_0  - D_0}{\pi^2}\sqrt\frac{\beta}{J_0}
\\[0.6cm]
\text{where }& \quad C_0 = \int_0^\infty dx\ \frac{1}{3 + e^{x^2}} \qquad\qquad D_0 = \int_0^\infty dx\ \frac{\ln x}{3 + e^{x^2}}
\end{align}

For the AFM calculation we proceed in a similar manner, but now only the $\ket\pm$ states are not sent to zero by $S^z(\boldsymbol \pi)$, and we have $S^z(\boldsymbol \pi)\ket - = -\ket +$ and $S^z(\boldsymbol \pi)\ket + = -\ket -$. This means that the $\beta$-proportional term only picks out momenta where $J(\kk) = 0$, which is only \emph{exactly} along the edge of the rBZ, which has measure zero in 2D, and therefore this term goes to zero when we take the $N\to+\infty$ limit (in the FM calculation, points close to this line also contribute to the sum). Therefore we focus on the adiabatic term:
\begin{align}
\chi_s^\text{iso}(\boldsymbol \pi) &= \frac1{N}\sum_{\nu\ne^E\mu} \frac{P_\mu -  P_\nu}{E_\nu - E_\mu}|\lang \nu \mid S^z(\boldsymbol \pi)\mid \mu \rang|^2 = \frac2{N}{\sum_{\mathbf k}}' \frac{e^{\beta J(\kk)} - 1}{J(\kk)(3 + e^{\beta J(\kk)})}
\end{align}
The $\beta J(\kk) \to +\infty$ limit of this integrand does not go to zero like the FM case, instead it goes to $1/J(\kk)$. This does not change the $\beta \to +\infty$ asymptotic behavior, as the divergence is caused by points with $\beta J(\kk) \lesssim 1$. Therefore, an expansion around $\beta J(\kk) = 0$ is justified, and we obtain:
\begin{align}
\chi_s^\text{iso}(\boldsymbol \pi) &= \frac2{N}{\sum_{\mathbf k}}' \frac{\beta(1 + \frac12\beta J(\kk) + \cdots)}{3 + e^{\beta J(\kk)}}.
\end{align}
We get a series of integrals with the same form as before, obtaining the same overall scaling with modified constants:
\begin{align}
\chi_s^\text{iso}(\boldsymbol \pi) &\approx \frac{C_\pi}{2\pi^2}\sqrt\frac{\beta}{J_0}  \cdot \ln(\beta J_0) + \frac{4\ln 2 \cdot C_\pi - D_\pi}{\pi^2}\sqrt\frac{\beta}{J_0}
\\[0.6cm]
\text{where }& \quad C_\pi = \int_0^\infty dx\ \frac{e^{x^2} - 1}{x^2(3 + e^{x^2})} \qquad\qquad D_\pi = \int_0^\infty dx\ \frac{(e^{x^2} - 1) \ln x}{x^2(3 + e^{x^2})}
\end{align}
These results have a divergence proportional to $\sqrt \beta \cdot \ln \beta$, explaining why our numerical results give a $\beta^\gamma$ scaling with a power $\gamma \approx 0.6 > 0.5$. This also shows that the FM and AFM susceptibilities have identical scaling, with the multiplicative constants being larger in the AFM case.

\subsection{$n = 4$: Scaling argument}
\label{appsub:n2-4}
Finally, we sketch the argument for $n = 4$. As in the $n = 2$ calculation, the antiferromagnetic singlet lies below the states with nonzero spin by an energy set by the superexchange coupling $J(\kk)$. Up to multiplicities and constants of order one, the partition function of each momentum sector can therefore be approximated by $Z_\kk \simeq 1 + e^{\beta J(\kk)}$. Looking at its hopping matrix \equref{eq:hopping-n4}, the exchange coupling energy scale is:
\begin{align}
J(\mathbf k) &= J_x(\mathbf k) + J_y(\mathbf k) \propto J_0(\cos^2 k_x + \cos^2 k_y).
\end{align}
This grows quadratically from $(\pi/2, \pi/2)$, hence we define $\delta\mathbf k = \mathbf k - (\pi/2, \pi/2)$ and write $J(\delta\mathbf k) \approx J_0 \cdot (\delta k)^2$. For the FM susceptibility, the numerator of the integral is proportional to $\beta$, and the denominator is just the partition function, as this calculation only includes same-energy states. Therefore, letting $\delta k_\text{max} \sim \pi/2$ and $x = \beta J_0 (\delta k)^2$:
\begin{align}
\chi_s^\text{iso}(\mathbf 0) &\sim \int d(\delta\mathbf k)\ \frac{\beta }{1 + e^{\beta J(\delta\mathbf k)}} \sim \int_0^{\delta k_\text{max}}d(\delta k) \frac{\beta (\delta k)}{1 + e^{\beta J_0 (\delta k)^2}} \sim \frac1{J_0}\int_0^{\beta J_0 \delta k^2_\text{max}}dx \frac{1}{1 + e^x} \sim \frac1{J_0}[1 - e^{-\beta J_0 \delta k^2_\text{max}}] \ \overset{\beta \to +\infty}{\to}\ \text{constant}
\end{align}
The AFM susceptibility will instead have a factor of $e^{\beta J(\delta\mathbf k)} - 1$ in the numerator, and ${J(\delta\mathbf k)(1 + e^{\beta J(\delta\mathbf k)})}$ in the denominator, as the eigenstates that enter into the calculation have energy $-J(\delta\mathbf k)$:
\begin{align}
\chi_s^\text{iso}(\boldsymbol \pi) &\sim \int d(\delta\mathbf k)\ \frac{e^{\beta J(\delta\mathbf k)} - 1}{J(\delta\mathbf k)(1 + e^{\beta J(\delta\mathbf k)})} \sim \int^{\delta k_\text{max}}d(\delta k) \frac{\delta k (e^{\beta J_0(\delta k)^2} - 1)}{J_0(\delta k)^2(1 + e^{\beta J_0 (\delta k)^2})}\sim \frac1{J_0}\int^{\beta J_0 \delta k^2_\text{max}}dx \frac{\tanh(x/2)}{x} \sim \frac1{J_0}\ln(\beta J_0)
\end{align}
where the lower limit is ignored, because the numerator goes to zero for $\delta k \to 0$, hence it adds an $O(1)$ correction. This explains why the FM susceptibility is finite for $n = 4$ while the AFM response diverges.

\section{Sampling and interpolation of heatmaps}
\label{app:heatmaps}

The MMHK model and its pairing counterpart are solved in the grand canonical ensemble, hence electron density $ n_e = \frac1N\lang \sum'_{\kk\alpha\sigma} \hat n_{\kk\alpha\sigma}\rang$ is set by the chemical potential $\mu$. Therefore, to solve the system at a fixed hole doping $x = 1 - \lang n_e\rang$ we bisect the function $x(\mu)$ up to a user-defined tolerance $\varepsilon_\mu$, and use the converged chemical potential in a new calculation, from which we compute observables.
This procedure is especially costly for $g > 0$, as for each iteration in the bisection process, self-consistency has to be achieved. As a large portion of the phase diagram has weak or no superconducting pairing, we perform this chemical potential search for $g = 0$, and then check that the $g > 0$ system solved at that $\mu$ has hole doping close to the desired value. If this does not occur, we perform a full bisection on $x(\mu)$ with $g > 0$, with a higher tolerance $\varepsilon_\Delta$ on the convergence of $\Delta$ for the bisection iterations.
Therefore, for each value of the vertical axis parameter, which are uniformly distributed, we have unequally spaced points along the horizontal axis. To produce a heatmap we generate a uniform square grid via one-dimensional linear interpolation of the data along the horizontal axis, for each value along the vertical axis. This explains why the noise in our plots in \secref{sec:results} is only along the horizontal direction.

\section{Relation between spectral function and pairing}
\label{app:spectral-res}
In this appendix, we argue that the spectral function at zero energy $A(0)$ is correlated with the superconducting $T_c$ of the MMHK model with pairing for every studied cluster size, while being mostly decoupled from the pairing amplitude at zero temperature $\Delta(T = 0)$ for $n > 1$.

\subsection{Zero temperature}
\label{app:spectral-T0}
\begin{figure}[ht]
  \centering
  \includegraphics[width=\linewidth]{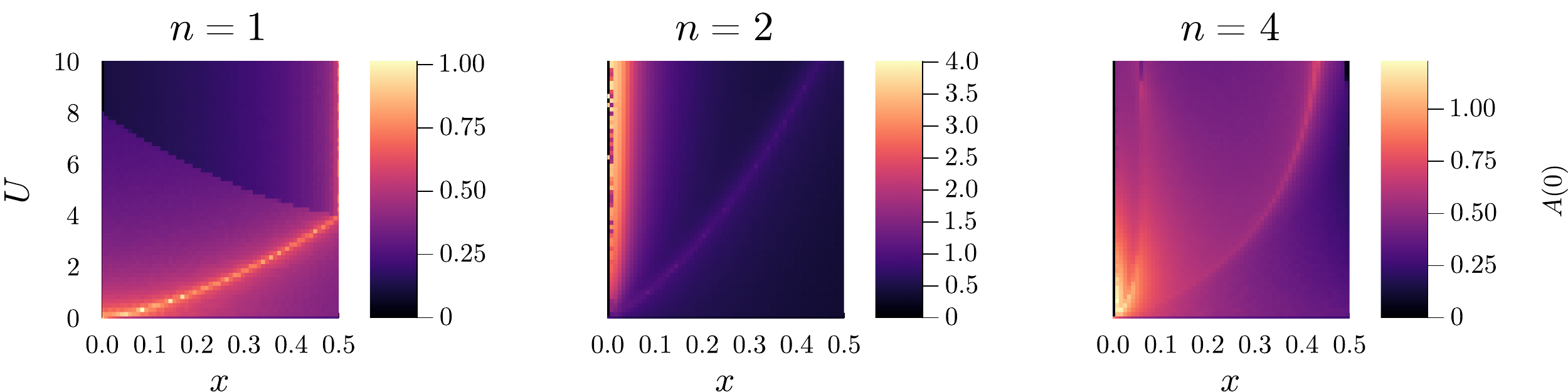}
  \caption{Spectral function at $\omega = 0$ for the MMHK model on a square lattice with NN hopping ${t = 1}$, as a function of hole doping $x$, interaction strength $U$, and number of mixed momenta $n$.\\
  \params{Calculations were performed with $t' = 0$, $L = 1024$, $T=0$, and a Lorentzian broadening factor $\eta = 0.004$. Note the different color scales on each panel}.}
  \label{fig:mmhk-rhoEF}
\end{figure}

In \figref{fig:mmhk-rhoEF}, we show the spectral function of the MMHK model at $\omega = 0$ (with $g = 0$), for the clusters studied in this work, as an interacting analogue of the density of states at the Fermi level. The Mott insulating phase is identified by the appearance of a gap in the spectral function, which corresponds to the points in the phase diagram where $A(0) = 0$. The Mott regime only exists at half filling, being destroyed immediately upon doping. For $n = 1$ a Mott state appears only for an interaction exceeding the bandwidth $U > W$, while for $n > 1$ any finite $U > 0$ turns the system into an insulator. This is caused by Fermi surface nesting along $(\pi, \pi)$, which for $n > 1$ is included in the set of mixing momenta~\cite{maiTwistingHubbardModel2026}.

Then, by comparison with \figref{fig:zeroT-delta}, we see that, for $n = 1$, the spectral function is strongly correlated with $\Delta$ at zero temperature. For $n = 2$, the large peak at small doping does not translate to large pairing, and we suggest that this is due to suppression from the nearby Mott phase. For $n = 4$, we observe further decoupling, especially in the $d$-wave channel, as for large $U \ge 4$ pairing is also reduced above $x \approx 0.3$ and vanishes by $x \approx 0.5$, despite the peak in the density of states (which originates from the non-interacting van Hove singularity).

\subsection{Finite temperature}
\label{app:U4}
\begin{figure}[ht]
  \centering
  \includegraphics[width=\linewidth]{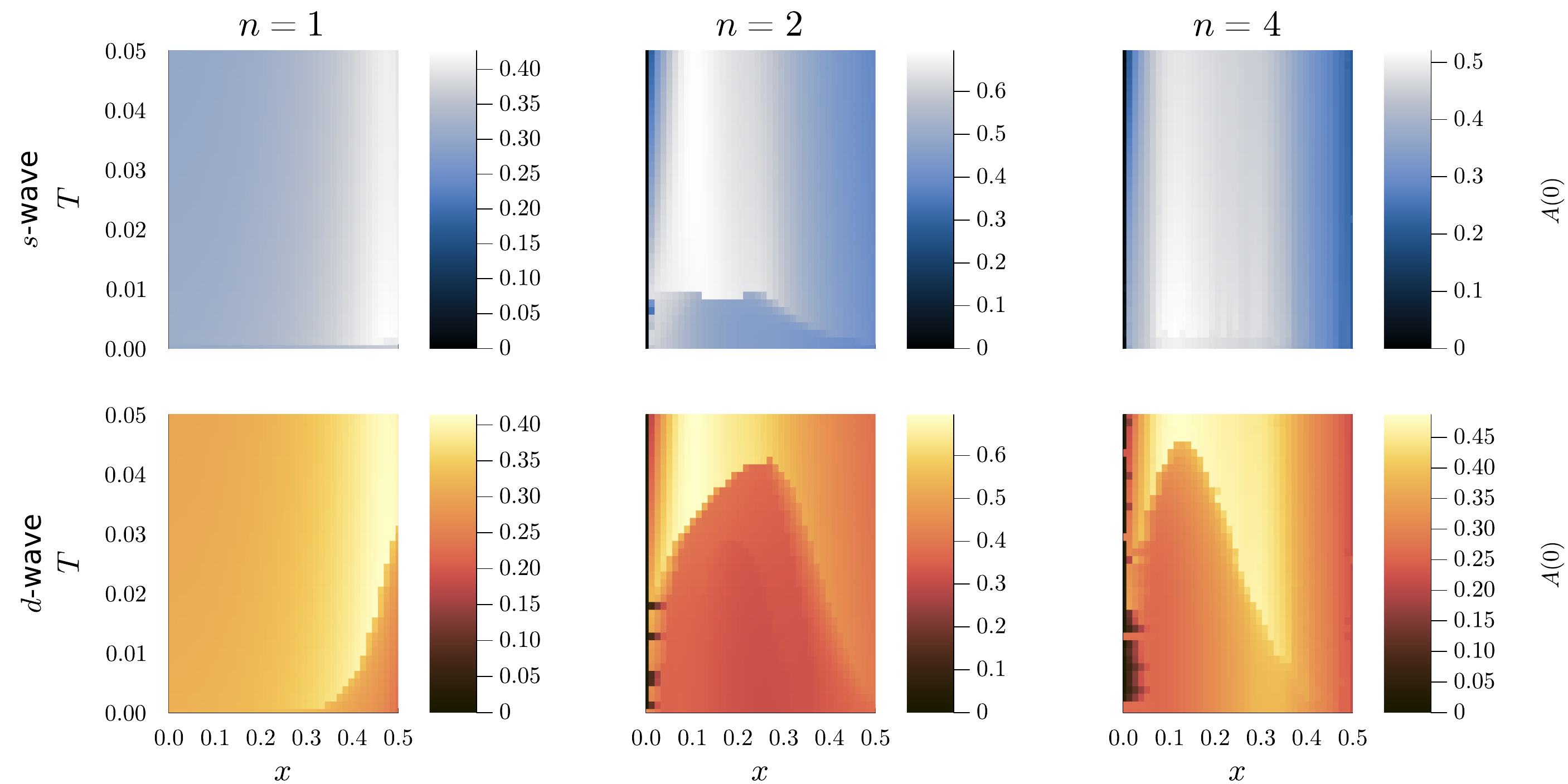}
  \caption{Spectral function at $\omega = 0$ for the mean-field MMHK+SC model, as a function of hole doping $x$, temperature $T$, number of mixed momenta $n$, and pairing symmetry. The system is half-filled at $x = 0.0$ and quarter-filled at $x = 0.5$.\\
  \params{Calculations were performed with the same parameters as \figref{fig:delta-U4}. A Lorentzian broadening factor $\eta = 0.1$ was used}.}
  \label{fig:mmhk-rhoEF-U4}
\end{figure}

In \figref{fig:mmhk-rhoEF-U4} we show the density of states associated with the calculation of \figref{fig:delta-U4} from the main text. We observe that a larger density of states above the superconducting dome is correlated with higher $T_c$, although it is not sufficient, as for example in the case of $n = 2$ with $d$-wave pairing, the maximum of $A(0)$ does not correspond to the maximum of $T_c(x)$.

\begin{figure}[ht]
  \centering
  \includegraphics[width=\linewidth]{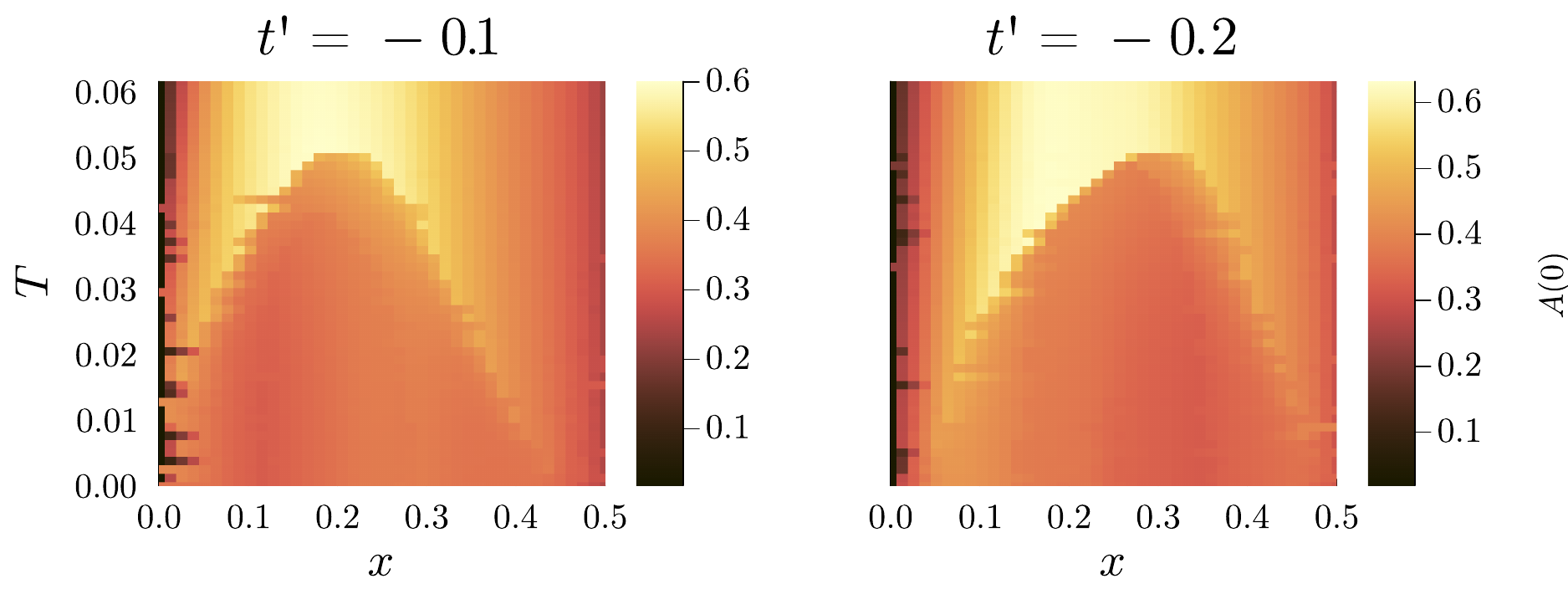}
  \caption{Spectral function at $\omega = 0$ for the mean-field MMHK+SC model with $n = 4$ and $d$-wave pairing, as a function of hole doping $x$ and temperature $T$, for $t' = -0.1$ (left) and $t' = -0.2$ (right). The system is half-filled at $x = 0.0$ and quarter-filled at $x = 0.5$.\\
  \params{Calculations were performed with the same parameters as \figref{fig:delta-U4-tp}. A Lorentzian broadening factor $\eta = 0.1$ was used}.}
  \label{fig:mmhk-rhoEF-U4-tp}
\end{figure}

In \figref{fig:mmhk-rhoEF-U4-tp} we show the density of states associated with the calculation of \figref{fig:delta-U4-tp} from the main text. The peak in the density of states shifts right, as does the superconducting dome.

\end{document}